\documentclass[11pt]{article}
\usepackage[dvipsnames]{xcolor}
\usepackage[utf8]{inputenc}
\usepackage[margin=2.5cm]{geometry}
\usepackage[english]{babel}
\usepackage{authblk}
\usepackage{abstract}
\usepackage{amsmath,amssymb}
\usepackage{mathrsfs}
\usepackage{graphicx}
\usepackage{tikz}
\usetikzlibrary{decorations.pathmorphing}
\usepackage{caption}
\usepackage{booktabs}
\usepackage{cite}
\usepackage[hyperfootnotes=true,colorlinks=true,linkcolor=blue,citecolor=purple]{hyperref}
\numberwithin{equation}{section}
\definecolor{purple}{rgb}{0.4,.2,0.7}

\def\ie{\begin{equation}\begin{aligned}}
\def\fe{\end{aligned}\end{equation}}

\begin{document}

\title{\vspace*{-1.5cm}{\normalsize\rm\hfill PUPT-2669 \\[-0.5\baselineskip] \rm\hfill  MIT-CTP/6187}
\\[1.5cm]\LARGE\bf 
Completing the Leading Stringy Corrections to \\
Type II Supergravity
}

\author[1]{Aidan Herderschee}
\affil[1]{MIT Center for Theoretical Physics -- a Leinweber Institute, Massachusetts Institute of Technology, Cambridge, MA 02139, USA}
\author[2]{Victor Ivo}
\author[2]{Henry W. Lin}
\affil[2]{Joseph Henry Laboratories and Leinweber Forum for Theoretical Physics, Princeton University, Princeton, NJ 08544, USA}
\author[3,4]{Yifan Wang}
\affil[3]{Center for Cosmology and Particle Physics, New York University, New York, NY 10003, USA}
\affil[4]{Institute for Advanced Study, Princeton, NJ 08540, USA}
\date{}

\maketitle

\begin{abstract}

Even at weak string coupling, massive string modes generate higher-derivative corrections to the low-energy supergravity action. The leading correction contains the $\mathcal{R}^{4}$ term, together with a large set of interactions involving the dilaton, the NS--NS $B$-field, and the RR fields. These interactions, many of which first contribute beyond four points, are essential for capturing the leading stringy effects on general backgrounds with flux. We compute the full bosonic completion of the $\mathcal{R}^{4}$ term at tree level in type IIA and type IIB string theories. We derive the type IIA couplings from a one-loop calculation in eleven-dimensional supergravity compactified on a circle and the type IIB couplings from tree-level string amplitudes through eight points. The two results agree under T-duality. Our results provide precision tests of holography: we compute the leading stringy corrections to the partition function of ABJM theory on a squashed three-sphere and to the sixth-order term in the small-mass expansion of the $\mathcal{N}=2^{*}$ super Yang--Mills partition function on the four-sphere. The latter is the first order that probes the interactions beyond four points around the AdS$_5\times{\rm S}^5$ vacuum. In both cases, we find agreement with results obtained via supersymmetric localization.
\end{abstract}

\vspace{1in}
\pagebreak
\setcounter{tocdepth}{3}
{\setlength{\parskip}{0pt}\tableofcontents}
\newpage

\section{Introduction}
\label{sec:intro}

At low energies, type II string theory is described by type II supergravity in ten dimensions.
The leading corrections to the scattering amplitudes of massless supergraviton modes come with eight derivatives. That they appear only at such a high derivative order is a consequence of the maximal supersymmetry underlying the theory. At weak coupling, these corrections in the string effective Euclidean action are generated by integrating out massive string modes at tree level~\cite{Gross:1986iv,Grisaru:1986vi}, 
\ie 
\label{eq:Sstring}
I= S_{\rm sugra}-{\zeta(3)\,\alpha'^3 \over 3\cdot 2^{11}\,(2\kappa_{10}^2)}\int d^{10} x \sqrt{g}\,e^{-3\phi/2}\big(1+{\cal O}(e^{2\phi})\big)  \left ( {\cal R}^4 +\dots \right) +{\cal O}(\alpha'^5)\,.
\fe
We use the Einstein frame metric $g_{\mu\nu}=e^{-\phi/2}g^{\rm string}_{\mu\nu}$, where $\phi$ is the dilaton with $g_s=e^{\langle\phi\rangle}$. The ${\cal O}(e^{2\phi})$ terms capture string loop corrections, $2\kappa_{10}^2=(2\pi)^7\alpha'^4$, and ${\cal R}^4$ is the curvature invariant 
\ie 
\label{eq:R4def}
{\cal R}^4&\equiv t_8 t_8 R^4-\frac{1}{8}\,\epsilon_{10}\epsilon_{10}R^4\,,\\
t_8t_8R^4&\equiv t^{\mu_1\cdots\mu_8}\,t^{\nu_1\cdots\nu_8}\,R_{\mu_1\mu_2\nu_1\nu_2}R_{\mu_3\mu_4\nu_3\nu_4}R_{\mu_5\mu_6\nu_5\nu_6}R_{\mu_7\mu_8\nu_7\nu_8}\,,\\
\epsilon_{10}\epsilon_{10}R^4&\equiv \epsilon^{\alpha\beta\mu_1\cdots\mu_8}\,\epsilon_{\alpha\beta\nu_1\cdots\nu_8}\,R_{\mu_1\mu_2}{}^{\nu_1\nu_2}R_{\mu_3\mu_4}{}^{\nu_3\nu_4}R_{\mu_5\mu_6}{}^{\nu_5\nu_6}R_{\mu_7\mu_8}{}^{\nu_7\nu_8}\,,
\fe
where $\epsilon_{10}$ is the Euclidean Levi-Civita tensor. In Lorentzian signature the second term of \eqref{eq:R4def} has the opposite sign. The $t_8$ tensor, symmetric under the exchange of its four index pairs, is fixed by
\ie
\label{eq:t8def}
t^{\mu_1\cdots\mu_8}M_{\mu_1\mu_2}M_{\mu_3\mu_4}M_{\mu_5\mu_6}M_{\mu_7\mu_8}=24\,{\rm tr}\,M^4-6\,({\rm tr}\,M^2)^2
\fe
for any antisymmetric matrix $M_{\mu\nu}$~\cite{Gross:1986iv}. 

The ${\cal R}^4$ term is further accompanied by a large set of interactions involving the dilaton, the NS--NS $B$-field and the RR fields which have been suppressed in \eqref{eq:Sstring}. These terms are crucial to fully characterize the leading stringy correction to type II supergravity, yet only a small fraction of them are known~\cite{Garousi:2020gio,Paulos:2008tn,Liu:2013dna,Liu:2019ses,Liu:2022bfg,Liu:2025uqu}. By holography~\cite{Maldacena:1997re,Gubser:1998bc,Witten:1998qj}, these interactions govern the leading correction to the planar strong-coupling limit of the dual gauge theory, so they are essential for testing holography beyond supergravity against supersymmetric localization~\cite{Pestun:2007rz,Kapustin:2009kz,Pestun:2016zxk}, lattice~\cite{Berkowitz:2016jlq,Pateloudis:2022ijr} or quantum simulations~\cite{Gharibyan:2020bab,Rinaldi:2021jbg,Maldacena:2023acv,Halimeh:2024bth}. 
In particular, localization gives exact results, non-perturbative in the coupling, for instance for $\mathcal{N}=4$ super Yang--Mills theory and for ABJM theory on spheres with supersymmetry deformations on the boundary. The dual supergravity solutions carry various Ramond--Ramond fluxes and all bosonic fields vary nontrivially over spacetime~\cite{Bobev:2013cja,Martelli:2011fu,Freedman:2013oja}. On such backgrounds the ${\cal R}^4$ term alone is not enough: all couplings in \eqref{eq:Sstring} contribute at the same order.

The main result of this paper is the complete determination, at tree level, of the bosonic terms that complete the ${\cal R}^4$ interaction in the type II string effective action \eqref{eq:Sstring}. 
Previous work on these interactions follows two methods, which we outline below.

The first method uses string and M-theory dualities to relate couplings of different fields. T-duality on a circle relates the couplings of type IIA and type IIB and mixes the metric, the $B$-field, the dilaton and the Ramond--Ramond fields~\cite{Garousi:2020gio,Garousi:2020lof,Liu:2013dna,Liu:2025uqu}. More general dualities have also been applied: heterotic/type IIA duality on K3 constrains the couplings of the $B$-field~\cite{Liu:2013dna}, M-theory on a two-torus and $SL(2,\mathbb{Z})$ fix the maximally $U(1)$-violating couplings of type IIB and the non-perturbative completion of the five-point axio-dilaton couplings~\cite{Liu:2022bfg,Liu:2025uqu} with further tests from compactifications on K3 and Calabi--Yau threefolds~\cite{Liu:2019ses,Liu:2022bfg}. A particularly elementary and powerful duality in this context is that between type IIA string theory and M-theory on a circle~\cite{Witten:1995ex,Townsend:1995kk}. Under this duality, the tree-level $\alpha'^3$ terms of type IIA arise from eleven-dimensional supergravity~\cite{Cremmer:1978km} at one loop, from the massive Kaluza--Klein modes of the massless eleven-dimensional fields on the circle~\cite{Green:1997as}. After Poisson resummation, the sum over the Kaluza--Klein momenta becomes a sum over the winding number $w$ of the loop around the circle, and the terms with $w\neq0$ produce\footnote{The one-loop box integral $\int d^{11}p/(p^2)^4 \sim \Lambda^3$. In the sector of winding number $w\neq 0$, the only length scale is $ R_{11}|w|$. Thus, relative to the Einstein--Hilbert term, the correction scales as $\ell_p^9\sum_{w\neq 0}(R_{11}|w|)^{-3}\propto\alpha'^3\zeta(3)$, where we used $\ell_p^3=R_{11}\alpha'$.} $\sum_{w\neq 0}|w|^{-3}=2\zeta(3)$, which explains the $\zeta(3)$ in \eqref{eq:Sstring}. In our recent work~\cite{Herderschee:2026ygp}, we used this relation to determine all terms involving the dilaton, the metric and the Ramond--Ramond one-form. Nevertheless, two difficulties remain. The T-duality arguments so far have covered only subsets of the fields, such as the NS--NS fields in~\cite{Garousi:2020gio,Garousi:2020lof}, while the couplings involving Ramond--Ramond fields are only partly known in \cite{Policastro:2006vt,Paulos:2008tn,Liu:2013dna,Liu:2019ses,Liu:2022bfg,Liu:2025uqu}. In the M-theory computation, a nonzero four-form flux brings new tensor structures into the one-loop fluctuation operators, and the simplifications that gave a compact formula in~\cite{Herderschee:2026ygp} are absent.

The second method uses supersymmetry together with input from string amplitudes. One can impose ten-dimensional supersymmetry directly on the action, correcting the supersymmetry variations and the action at the same time, known as the Noether method in supergravity~\cite{deRoo:1992sm,Peeters:2000qj,Green:1998by}.
In type IIB, Green and Sethi used it to fix the dependence of the ${\cal R}^4$ coefficient on the axio-dilaton~\cite{Green:1998by} and at tree level this is the factor $e^{-3\phi/2}$ in \eqref{eq:Sstring}.
Alternatively, superamplitudes provide an efficient way to classify on-shell supersymmetry invariants. For example, in type IIB, the four-point superamplitude is fixed uniquely by supersymmetry to be~\cite{Boels:2012zr,Wang:2015jna} 
\ie
\label{eq:A4}
{\cal A}_4=\delta^{16}(Q)\,f(s,t,u)\,,\qquad 
\fe
where $Q$ is the total supercharge in on-shell superspace and $\delta^{16}(Q)$ imposes supermomentum conservation \cite{Caron-Huot:2010nes,Boels:2012zr}. Expanding $\delta^{16}(Q)$ in the Grassmann coordinates gives the tensor structures of all four-point component amplitudes: for four gravitons it produces exactly $t_8t_8R^4$, the part of \eqref{eq:R4def} that contributes to the amplitude. In type IIB string theory, one further has at tree level
\ie 
f(s,t,u)=\frac{1}{stu}+\frac{\zeta(3)\,\alpha'^3}{32}+{\cal O}(\alpha'^5)\,.
\label{fexp}
\fe 
The coefficient $1/32$ in \eqref{fexp} holds for Mandelstam variables normalized as
\begin{equation}
s=-(k_1+k_2)^2\,,
\end{equation}
and similarly for $t$ and $u$, where $k_r$ are the external momenta in mostly-plus signature. 
Matching \eqref{eq:Sstring} to this amplitude completely fixes the four-point couplings in \eqref{eq:Sstring}, up to field redefinitions and total derivatives~\cite{Policastro:2006vt}. More generally, the independent supersymmetric contact couplings at $n\geq4$ points are packaged into supervertices~\cite{Wang:2015jna}, which carry $\pm2(n-4)$ units of charge under the $U(1)$ R-symmetry of type IIB supergravity, in the normalization of Section~\ref{sec:iib-strings} where $P$ has charge 2. Supersymmetry relates their coefficients~\cite{Wang:2015jna,Wang:2015aua,Green:2019rhz}: at tree level, those of the charged supervertices, which give the maximally $U(1)$-violating amplitudes~\cite{Boels:2012zr,Green:2019rhz}, are fixed rational multiples of the ${\cal R}^4$ coefficient. Together with factorization, all tree amplitudes at this order are thus in principle determined by the four-point amplitude. The difficulty is to go from these on-shell statements to the explicit action. Supercharges act linearly on the external states, while the nonlinearity of supersymmetry on the fields is precisely encoded in factorization: an $n$-point amplitude contains exchange diagrams built from couplings with fewer fields, and the contact terms that complete them, for example in the $U(1)$-neutral sector, are not given by the supervertices. Nor can they be obtained from BCFW recursion~\cite{Britto:2004ap,Britto:2005fq}, even in its supersymmetric form in ten dimensions~\cite{Boels:2012ie}, since the ${\cal R}^4$ supervertex has no poles and arises entirely from the boundary term of the recursion~\cite{Wang:2015jna}. The Noether method, in turn, becomes unmanageable at higher orders in the fields.

In this paper we advance both methods and complete the analysis. For type IIA, we extend~\cite{Herderschee:2026ygp} to general M-theory backgrounds with four-form flux and expand the one-loop effective action of eleven-dimensional supergravity in ten-dimensional Lorentz-invariant operators, whose coefficients we fix by evaluating the one-loop result exactly at random values of the fields and their derivatives at a point. For type IIB, we follow the second method and supply the missing step, the contact terms that complete the exchange diagrams, using tree-level string amplitudes with up to eight external states~\cite{Kawai:1985xq,Mafra:2011nv,Mafra:2011nw,Schlotterer:2012ny,Broedel:2013aza,Stieberger:2013wea,Stieberger:2014hba,Schlotterer:2018zce}. We build the action one number of fields at a time: at each step, we subtract from the $\alpha'^3$ term of the string amplitude the exchange diagrams built from the couplings already determined, and the remainder fixes the new contact terms, while the maximally $U(1)$-violating couplings are given by the charged supervertices mentioned above. This turns the on-shell statement into an explicit action. 

In both cases every coefficient is determined uniquely by linear equations with rational coefficients, and we solve them exactly with computer algebra, working modulo large primes. Finally, the two methods meet: the T-dual of the type IIA action agrees with the type IIB action. Since the former assumes only that type IIA string theory is dual to M-theory on a circle, and the latter uses only string amplitudes and supersymmetry, this is also a nontrivial test of string and M-theory dualities beyond the two-derivative level, for all bosonic couplings at this order, including those with Ramond--Ramond fluxes.  

In both type IIA and type IIB, the resulting interactions are Lorentz-invariant terms built from the following covariant letters (see below): the curvature, the field strengths (including the gradients of the scalars) and their covariant derivatives. Since each letter carries at least one derivative, each term contains at most eight letters, and the tree-level correction takes the form
\ie
L^{{\cal R}^4}=\sum_{n=4}^{8}\sum_i c^{(n)}_i\,{\cal O}^{(n)}_i\,,
\label{eq:R4sum}
\fe
where ${\cal O}^{(n)}_i$ are eight-derivative operators built from $n$ letters and $c^{(n)}_i$ are rational numbers, different for type IIA and IIB, which we provide in a supplementary \href{https://github.com/victorivo4/alpha3-bosonic-action}{GitHub} repository\footnote{\url{https://github.com/victorivo4/alpha3-bosonic-action}} (${\cal O}(10^5)$ for each theory). For type IIB, the repository lists 266,301 monomials, which are not reduced to the basis of Table~\ref{tab:numterms}. The field strengths in the letters carry appropriate dilaton factors so that the letters are invariant under the shift symmetry $\phi\to\phi+c$ of supergravity~\cite{Cremmer:1997ct} (in type IIB, they are the $SL(2,\mathbb{R})$-covariant 1-form $P$ and 3-form $G$~\cite{Schwarz:1983qr,Howe:1983sra}). Undifferentiated dilatons then appear only through the overall $e^{-3\phi/2}$ in \eqref{eq:Sstring}. This follows from the amplitudes: in Einstein frame, the ${\cal O}(\alpha'^3)$ term of a tree-level string amplitude depends on $g_s=e^{\langle\phi\rangle}$ only through an overall $g_s^{-3/2}$, and the leading soft limit of a dilaton is the derivative with respect to $\langle\phi\rangle$ of the amplitude with the soft leg removed~\cite{Ademollo:1975pf, Shapiro:1975cz, Green:2019rhz, DiVecchia:2015oba, DiVecchia:2016szw}. Applied one dilaton at a time, this fixes all couplings of undifferentiated dilatons in terms of the amplitudes without them, so they are not independent unknowns in \eqref{eq:R4sum}.\footnote{In type IIB the infinitely many supervertices~\cite{Wang:2015jna, Wang:2015aua} are consistent with the finite sum \eqref{eq:R4sum}: their extra legs are undifferentiated $\tau$, from $e^{-3\phi/2}$ and from the letters.}

With the action in explicit form, the leading stringy correction to the on-shell action, and hence to observables such as sphere partition functions, is obtained by evaluating the local terms in \eqref{eq:R4sum} on the two-derivative solution and integrating over spacetime, since at this order the correction to the solution does not contribute, up to boundary terms. On a general background, this is more efficient than evaluating the 11d one-loop determinant directly, as was done on simpler backgrounds in~\cite{Herderschee:2026ygp}. We illustrate this with ABJM theory on a squashed three-sphere~\cite{Martelli:2011fu} in type IIA and $\mathcal{N}=2^{*}$ super Yang--Mills theory on ${\rm S}^4$ in type IIB \cite{Bobev:2013cja,Bobev:2018hbq}, whose sphere partition functions are known exactly from localization~\cite{Pestun:2007rz,Kapustin:2009kz,Nosaka:2015iiw,Chester:2021gdw}. Their leading corrections receive contributions from operators with every number of fields from four to eight.  
For the ABJM theory, we find exact agreement with the localization result for the free energy in the presence of squashing or a single mass. 
For $\mathcal{N}=2^{*}$ we evaluate the bulk integral at sixth order in the mass in closed form, which is the first order that is not fixed by the four-point couplings and is free of boundary counterterms on the AdS vacuum, and the result reproduces the localization value, despite near-complete cancellations, in our basis, between operators with different numbers of fields.

The rest of the paper is organized as follows. In Section~\ref{sec:iia} we derive the type IIA action from eleven-dimensional supergravity at one loop. In Section~\ref{sec:iib} we derive the type IIB action from string amplitudes and supersymmetry, and compare it with the T-dual of the type IIA action. Section~\ref{sec:applications} presents select applications on our complete nonlinear bosonic actions.
The appendices contain the technical details and a further application of the type IIA action for the thermal free energy of the BMN matrix model~\cite{Berenstein:2002jq} in Appendix~\ref{app:thermal-bmn}.

\section{Type IIA action from M-theory at one loop}\label{sec:iia}

We discuss the derivation of the full eight-derivative action $\Delta S_{\rm IIA}$ of type IIA string theory from a one-loop computation in 11d supergravity \cite{Green:1997as,Russo:1997mk, Herderschee:2026ygp}. A compact formula for this action was derived in Section 3 of \cite{Herderschee:2026ygp} in the special case that the 4-form field strength $G_{4}$ in 11d is zero, which implies that the 10d 3-form and 4-form field strengths $H_{3}$ and $F_{4}$ are zero. As discussed in \cite{Herderschee:2026ygp}, if $G_{4} \neq 0$, the simplifications that led to the simple formula for $\Delta S_{\rm IIA}$ are lost, due to new tensor structures involving $G_{4}$ appearing in the fluctuation operators. 

However, as discussed in \cite{Herderschee:2026ygp}, the procedure to obtain $\Delta S_{\rm IIA}$ from the one-loop calculation in 11d supergravity is still the same. Indeed, as checked in \cite{Herderschee:2026ygp}, computing $\Delta S_{\rm IIA}$ this way in ${\rm AdS}_4\times\mathbb{CP}^3$ reproduces the known corrections to the free energy in the ABJM theory \cite{Aharony:2008ug} expected from localization~\cite{Kapustin:2009kz,Drukker:2010nc,Fuji:2011km,Marino:2011eh}. This means that the eight-derivative term is implicitly defined by a one-loop computation, but the explicit expansion of $\Delta S_{\rm IIA}$ in terms of the background fields was not obtained in \cite{Herderschee:2026ygp}. It would be useful to have such an explicit expression in terms of monomials in the $10d$ background fields, such as $R^{4}$ and $R^{3}F_{4}^{2}$, because it would allow it to be efficiently computed in any background. 

In this section, we obtain such an expression. The formula contains about $4.5 \times 10^{5}$ monomials in its off-shell form (and about $10^{5}$ on-shell upon fixing the scheme ambiguities). Being too long to print, we instead provide it in the supplementary \href{https://github.com/victorivo4/alpha3-bosonic-action}{GitHub} repository. 
Moreover, deriving such a formula ``by hand'' is out of reach, and to obtain it we have to rely on exact computer algebra. The goal of this section is therefore to explain the steps of the computation in a simple enough way that they can be followed and checked in simple examples by hand.

\subsection{Heat kernel}
\label{sec:iia-heat-kernel}

The starting point is 11d supergravity \cite{Cremmer:1978km}. The degrees of freedom of the theory are the metric $g_{MN}$, a three-form field $A_{3}$, and a gravitino $\psi_{M}$. The bosonic Euclidean action of the theory is given by
\begin{equation}
I_{E}=\frac{1}{2\kappa_{11}^{2}}\int d^{11}x\sqrt{g}\bigg(-R+\frac{1}{48}G_{MNPQ}G^{MNPQ}\bigg)+\frac{i}{12\kappa_{11}^{2}}\int A_{3}\wedge G_{4}\wedge G_{4}, \qquad G_{4}=dA_{3}
\end{equation}
with gamma matrices satisfying $\gamma^0\gamma^1\cdots\gamma^{10}=-i$ in a positively oriented orthonormal frame; supersymmetry correlates this choice with the sign of the Chern--Simons term.

We consider an 11d background where the geometry is compactified on a circle along the $z$ direction as
\begin{equation}\label{eq:11d_back}
\begin{gathered}
ds^2=h_{ij}dx^idx^j+\rho^2(dz+C_1)^2\,,\qquad \rho=e^{2\phi/3}\,,\qquad z\sim z+L_0\,,\\
A_3=C_3+B_2\wedge(dz+C_1)\,,\qquad G_4=F_4+H_3\wedge(dz+C_1)\,,\\
F_2=dC_1\,,\qquad H_3=dB_2\,,\qquad F_4=dC_3+B_2\wedge F_2 \,.
\end{gathered}
\end{equation}
Here $C_1$, $B_2$ and $C_3$ are one-, two- and three-forms in ten dimensions, respectively. The function $\rho(x)$ parametrizes the local size of the circle. The metric $h_{ij}$ is $e^{-\phi/6}$ times the Einstein-frame metric of \eqref{eq:Sstring}. Here, the background fields depend only on the $10$d coordinates $x^{i}$, and the fermions are periodic around the circle.

We will be interested in studying the parity-even part of the one-loop effective action, $\Gamma_{\text{even}}$, of the $11$d supergravity fields around the background \eqref{eq:11d_back}. We perform a usual gauge fixing for the metric, three-form, and gravitino degrees of freedom (see Appendix \ref{app:gauge-fixing} for more details). The one-loop determinant $Z_{\rm{1-loop}}$ then factorizes into a product of $8$ factors, each the determinant of a Laplace-type operator $\Delta_{s}$ over a bundle of rank $d_{s}$ as
\begin{equation}
|Z_{\text{1-loop}}|=\prod_s\big(\det\Delta_s\big)^{-w_s/2}\,,\qquad
\Gamma_{\text{even}}=-\log|Z_{\text{1-loop}}|=\frac12\sum_s w_s\operatorname{Tr}\log\Delta_s .
\end{equation}
The metric and three-form fluctuations are coupled by the flux and form a single block $B$ with $d_B=66+165=231$. The ghost operator is block-triangular, so its determinant factorizes into the diffeomorphism ghosts and a chain of ghosts from the
three-form. The gravitino gives three factors: its own Pfaffian, the Faddeev--Popov determinant of the supersymmetry ghosts, and the Nielsen--Kallosh factor from the gauge average. For these fermions, the $\Delta_s$ are the square of the appropriate first-order operator, $\Delta_s=-(D+W_s)^2$, so these factors give the modulus of the fermion Pfaffians and determinants; their phase is dropped, since it is already at order $g_{s}^{0}$\footnote{The phase is governed by the eta invariant of the fermion fields, which contains the parity-odd term $C_3\wedge X_8$~\cite{Vafa:1995fj, Duff:1995wd}. Upon circle reduction this gives the one-loop term $B_2\wedge X_8$ of type IIA.}.
\begin{center}
\begin{tabular}{lllrr}
block & fields & bundle & $d_s$ & $w_s$\\\hline
$B$ & metric + three-form & $\mathrm{Sym}^2V\oplus\Lambda^3V$ & 231 & $1$\\
diff & diffeomorphism ghosts & $V$ & 11 & $-2$\\
2 & two-form ghosts & $\Lambda^2V$ & 55 & $-2$\\
1 & one-form ghosts-for-ghosts & $V$ & 11 & $3$\\
0 & zero-form ghosts & $\mathbf 1$ & 1 & $-4$\\
$VS$ & gravitino & $V\otimes\Sigma$ & 352 & $-\tfrac12$\\
$Q$ & supersymmetry ghosts & $\Sigma$ & 32 & $1$\\
$D$ & gauge-average (Nielsen--Kallosh) & $\Sigma$ & 32 & $\tfrac12$
\end{tabular}
\end{center}
The weighted dimensions add to zero, $128-128=0$, with the two terms being the bosonic and fermionic degrees of freedom of 11d supergravity. 

As in \cite{Herderschee:2026ygp}, we will be interested in the eight-derivative contribution to $\Gamma_{\text{even}}$ coming from modes winding around the M-theory circle, since these reproduce the tree-level $\alpha'^{3}$ correction in type IIA string theory  \cite{Green:1997as}. To isolate it, we write each determinant in proper-time form,\footnote{We use $\log\lambda=-\int_0^\infty\frac{d\tau}{\tau}\big(e^{-\tau\lambda}-e^{-\tau}\big)$; the subtracted term is proportional to $\mathrm{Str}\,1=\sum_{s}w_{s}d_{s}=0$ and drops out.}
\begin{equation}
\label{eq:proper}
\Gamma_{\text{even}}=-\frac{1}{2}\int\frac{d\tau}{\tau} \sum_{s}w_{s}\mathrm{Tr}_{s}\,e^{-\tau \Delta_{s}}=-\frac{1}{2}\int \frac{d\tau}{\tau}\int d^{11}x\sqrt{g}\,\mathrm{Str}\,K(x,x,\tau)
\end{equation}
where $K_{s}(x,y,\tau)$ is the heat kernel of $\Delta_{s}$ and $\mathrm{Str}\,K=\sum_{s}w_{s}\mathrm{tr}_{s}\,K_{s}$ is a weighted trace over bundle indices only. The diagonal $K(x,x,\tau)$ is a scalar, so the effective action density at a point $x_{0}$ can be computed using any coordinates, and we choose them to make the computation as simple as possible. 

We choose coordinates around $x_{0}$ in which the background is independent of $z$ and the eleven-dimensional metric is $g_{AB}(x_{0})=\delta_{AB}$. On the base, we use Riemann normal coordinates of $h$, with the frame parallel-transported along radial geodesics, and we take $C_1$ in radial gauge, $x^iC_i=0$. In addition, we rescale $z$ by $\rho(x_0)$, so that the circle coordinate has period $\ell=\rho(x_0)L_0$, the length of the circle at $x_0$. Rather than $\Delta_s$ itself, we use the operator acting on $g^{1/4}$ times the fluctuation,
\begin{equation}
\hat\Delta_s=g^{1/4}\,\Delta_s\,g^{-1/4}.
\label{eq:halfdensity}
\end{equation}

$\hat\Delta_s$ has the same spectrum and $\det\hat\Delta_s=\det\Delta_s$; its advantage is that it is symmetric with respect to the flat measure $d^{11}x$. In these coordinates, each operator takes the form
\begin{equation}
\hat{\Delta}_{s}=-(\delta^{AB}+m^{AB}(x))\partial_{A}\partial_{B}+a_{s}^{A}(x)\partial_{A}+b_{s}(x)\,,\qquad m(x_{0})=0
\end{equation}
where $m$ is the deviation of the inverse metric from the $\delta^{AB}$, and unlike $m$ the coefficients $a_s$ and $b_s$ do not vanish at $x_{0}$. Every Taylor coefficient of $m$, $a_{s}$ and $b_{s}$ at $x_{0}$ is a polynomial in the curvature of $h$, the fluxes, and their covariant derivatives at $x_{0}$. For example, since $h^{ij}=\delta^{ij}+\frac{1}{3}R^{i}{}_{k}{}^{j}{}_{l}\,x^kx^l+\dots$ in normal coordinates and $C_i=\frac{1}{2}x^jF_{ji}+\dots$ in radial gauge, the metric coefficient starts as
\begin{equation}
m^{ij}=\tfrac13R_{ikjl}\,x^kx^l+\dots\,,\qquad m^{iz}=-\tfrac12\,\rho(x_0)\,x^jF_{ji}+\dots\,\,.
\end{equation}

Having chosen these coordinates, we can compute the heat kernel systematically via a ``plane-wave'' method. The idea is that one can represent the heat kernel as
\begin{equation}
\hat{K}_{s}(x,y,\tau)=e^{-\tau \hat{\Delta}_{s}}\delta(x-y)
\end{equation}
where $\hat{\Delta}_{s}$ acts on $x$, and $\delta(x-y)$ is the delta function for the flat measure, periodic along the circle. This kernel is related to that of $\Delta_s$ by $\hat K_s(x,y,\tau)=g^{1/4} (x)\,K_s(x,y,\tau)\,g^{1/4}(y)$, so that $\hat K_s(x_0,x_0,\tau)=K_s(x_0,x_0,\tau)$ because $\sqrt{g(x_0)}=1$. We then write the representation of the delta function in terms of plane waves with momentum $p^{A}=(p^{i},p^{z})$. Since the circle direction has size $\ell$, the coordinate momentum along the $z$ coordinate is discretized as $p_{n}^{z}=\frac{2\pi n}{\ell}$, therefore
\begin{equation}
\label{eq:KDeltasp}
\hat{K}_{s}(x_{0},x_{0},\tau)=\frac{1}{\ell}\sum_{n}\int \frac{d^{10}p}{(2\pi)^{10}}e^{-i p\cdot x}e^{-\tau \hat{\Delta}_{s}}e^{ip\cdot x}|_{x_{0}}=\frac{1}{\ell}\sum_{n}\int \frac{d^{10}p}{(2\pi)^{10}}e^{-\tau \hat{\Delta}_{s,p}}1|_{x_{0}}
\end{equation}
where we introduced the conjugated fluctuation operator $\hat{\Delta}_{s,p}=e^{-i p \cdot x}\hat{\Delta}_{s}e^{i p \cdot x}$. The effect of the conjugation by the plane wave is simply to shift $\partial_{A}\rightarrow \partial_{A}+i p_{A}$ in $\hat{\Delta}_{s}$. More specifically, we can write
\begin{equation}
\label{eq:Vsexp}
e^{-\tau\hat{\Delta}_{s,p}}=e^{-\tau p^{2}}e^{-\tau\mathcal{V}_{s}}\text{ , with}\quad \mathcal{V}_{s}=m^{AB}p_{A}p_{B}-2i(\delta^{AB}+m^{AB})p_{A}\partial_{B}+ia_{s}^{A}p_{A}+\hat{\Delta}_{s}
\end{equation}
and then evaluate the heat kernel by expanding the exponent into powers of $\mathcal{V}_{s}$. The integral over $p$'s can therefore be done by Wick contracting the polynomials in $p$ obtained at each term. Moreover, the functions $m$, $a$ and $b$ have a Taylor series expansion around $x=x_{0}$, and the only terms that survive the evaluation at $x=x_{0}$ are those whose powers of $x-x_{0}$ are soaked up by derivatives. The coefficients of higher powers of $x-x_{0}$ contain higher derivatives of the background, so these rules are enough to evaluate \eqref{eq:KDeltasp} at any finite order in the derivative expansion. 

However, the contribution which gives rise to the tree-level action in type IIA string theory comes from modes with non-zero winding around the circle. To isolate it, we Poisson-resum the sum over the circle momentum,
\begin{equation}
\frac{1}{\ell}\sum_{n\in\mathbb Z}f\big(p^z_n\big)=\sum_{w\in\mathbb Z}\int\frac{dp^z}{2\pi}\,e^{ip^zw\ell}f\big(p^z\big)\,.
\label{eq:poisson}
\end{equation}
The term with $w=0$ is the same as if the circle were non-compact, and a local term of 11d supergravity, so it is at $g_{s}^{0}$, and we drop it. The terms with $w\neq0$ are the contributions of worldlines winding $w$ times around the circle. For them, the computation is the same eleven-dimensional plane-wave integral as before, with the extra phase $e^{ip^zw\ell}$.

Only finitely many terms of $e^{-\tau\mathcal V_s}=\sum_j\frac{(-\tau)^j}{j!}\mathcal V_s^j$ contribute at eight derivatives. In particular, since $m(x_{0})=0$, each term in $\mathcal{V}_{s}$ with a coefficient such as $m$, $a$ or $b$ contains at least one derivative in the background. Therefore, we can restrict ourselves to contributions where at most $8$ such coefficients appear. However, $\mathcal{V}_{s}$ also contains free derivative terms such as $-\partial^{2}$ and $-2i p \cdot \partial$ that do not involve derivatives of the background, but need to pair up with factors of $x-x_{0}$ to be non-zero. There can be at most $8$ factors of $x-x_{0}$ since each comes with a derivative of the background, so there are at most $8$ such free terms and $j \leq 8+8=16$. The term at 8 derivatives with the smallest $j$ is 4 copies of $b(x_{0})$ and no factors of $p$; therefore, only terms with $4\leq j \leq 16$ contribute at 8 derivatives.

Keeping the terms with eight derivatives acting on the background fields, we write
\begin{equation}
\big[\mathcal V_s^j1\big]_{x_0,\,8}=T_s^{(j)}{}^{A_1\cdots A_{2r}}\,p_{A_1}\cdots p_{A_{2r}},\qquad r=j-4,\qquad 4\le j\le16 
\label{eq:Tdef}
\end{equation}
where the number of $p$'s at a given $j$ was fixed by the fact that $T$ has eight derivatives in the background and $\big[\mathcal V_s^j1\big]_{x_0,\,8}$ needs to have energy dimension $2j$. The momentum integrals are then done monomial by monomial. The base momenta are integrated against the Gaussian $e^{-\tau p_ip_i}$, which gives $(4\pi\tau)^{-5}$ times Wick contractions with $\langle p_ip_j\rangle=\delta_{ij}/2\tau$. For the circle momentum, \eqref{eq:poisson} gives 
\begin{equation}
\int\frac{dp^z}{2\pi}\,e^{ip^zL_{w}}\,(p^z)^{2k}\,e^{-\tau(p^z)^2}=\big(-\partial_{L_{w}}^2\big)^k\,\frac{e^{-L_{w}^2/4\tau}}{\sqrt{4\pi\tau}},\qquad L_{w}=w\ell .
\end{equation}
A term of \eqref{eq:Tdef} with $k$ pairs of circle momenta comes with $\tau^{j}\tau^{-(j-4-k)}=\tau^{4+k}$ after the base integral, due to the $\tau^{j}$ in the vertex and the Wick contractions of the base momentum. The proper-time integral in \eqref{eq:proper} then gives
\begin{equation}
\int_0^\infty\frac{d\tau}{\tau}\,\frac{\tau^{4+k}}{(4\pi\tau)^{5}}\big(-\partial_{L_{w}}^2\big)^k\frac{e^{-L_{w}^2/4\tau}}{\sqrt{4\pi\tau}}
\;\propto\;\Gamma\big(\tfrac32-k\big)\big(-\partial_{L_{w}}^2\big)^k\Big(\frac{L_{w}^2}{4}\Big)^{k-\frac32}.
\end{equation}
All terms are therefore proportional to $|L_{w}|^{-3}=|w\ell|^{-3}$, and relative to $k=0$ the circle momentum is weighted by
\begin{equation}
(p^z)^0\to1\,,\qquad (p^z)^2\to-1\,,\qquad (p^z)^{2k}\to0\quad(k\ge2)\,,
\label{eq:zrule}
\end{equation}
since $\partial_L^{2k}L^{2k-3}=0$ for $k\ge2$. The circle momentum thus does not behave as a Gaussian variable: its second moment is negative and its higher moments vanish. The sum over windings gives $\sum_{w\neq0}|w|^{-3}=2\zeta(3)$.

After these integrals, each monomial $p_{A_1}\cdots p_{A_{2r}}$ in \eqref{eq:Tdef} is replaced by a number $\mathcal W_{A_1\cdots A_{2r}}$ (the common factors of $\tau$, $\ell$ and $2\zeta(3)$ are collected in the prefactor below). The rule for $\mathcal W_{A_1\cdots A_{2r}}$ depends only on how many of the indices point along the circle:
\begin{itemize}
\item no index along the circle: $\mathcal W$ is the Gaussian moment of the base momenta, $2^{-r}$ times the sum over all ways of pairing the indices of products of $\delta$'s;
\item exactly two indices along the circle: $\mathcal W$ is minus the Gaussian moment of the remaining $2r-2$ base indices;
\item four or more indices along the circle: $\mathcal W=0$.
\end{itemize}
For example,
\begin{gather}
\mathcal W_{ij}=\tfrac12\delta_{ij}\,,\qquad \mathcal W_{zz}=-1\,,\nonumber\\
\mathcal W_{ijkl}=\tfrac14\big(\delta_{ij}\delta_{kl}+\delta_{ik}\delta_{jl}+\delta_{il}\delta_{jk}\big)\,,\qquad
\mathcal W_{ijzz}=-\tfrac12\delta_{ij}\,,\qquad \mathcal W_{zzzz}=0 .
\end{gather}

Restoring the measure, $\sqrt g=\rho\sqrt h$ in the original coordinates, and combining it with the factor $\ell^{-3}=\rho^{-3}L_0^{-3}$ from the winding sum, turns it into $\sqrt h\,\rho^{-2}$, and with $L_0=2\pi\sqrt{\alpha'}$ we find 
\begin{equation}
\Delta S_{\rm IIA}=-\frac{\zeta(3)\alpha'^3}{384\,(2\kappa_{10}^2)}\int d^{10}x\,\sqrt h\,\rho^{-2}\,\mathcal J_8\,,
\qquad
\mathcal J_8=24\sum_{j=4}^{16}\frac{(-1)^j}{j!}\,\mathrm{Str}\Big(T^{(j)}{}^{A_1\cdots A_{2r}}\Big)\,\mathcal W_{A_1\cdots A_{2r}}\,,
\label{eq:J8}
\end{equation}
where the factor 24 normalizes $\mathcal J_8$ so that a constant potential gives $\mathrm{Str}\,b^4$. Terms with fewer than eight derivatives are absent: the term without derivatives is proportional to $\mathrm{Str}\,1=0$, and terms with two, four or six derivatives would be corrections to the type IIA action that supersymmetry forbids.\footnote{The two-derivative term is proportional to the trace of the eleven-dimensional Einstein equation and so vanishes on shell.} 
Comparing with \eqref{eq:Sstring}, $\Delta S_{\rm IIA}$ is the eight-derivative term there, with the Lagrangian $L^{{\cal R}^4}_{\rm IIA}$ of \eqref{eq:R4sum} given by \ie 
\sqrt{g}\,e^{-3\phi/2}L^{{\cal R}^4}_{\rm IIA}=16\sqrt{h}\,\rho^{-2}\mathcal J_8\,.
\label{J8LIIA}
\fe 

\subsection{The action in a basis of operators}

Equation~\eqref{eq:J8} gives $\mathcal J_8$ at a point, but not yet as a sum of operators. Every factor in $T^{(j)}$ is a Taylor coefficient at $x_0$ of $m^{AB}$, $a_s^A$ or $b_s$ in the coordinates chosen above. Written out, \eqref{eq:J8} is a sum of $89{,}966$ traces of products of Taylor coefficients, each with a known rational prefactor. Each Taylor coefficient is a polynomial in the covariant derivatives of the background fields at $x_0$, with frame indices. We call the set of background fields and their covariant derivatives at that point the ``jets'' of the background. The building blocks, which we call letters, are the Riemann tensor $R_{ijkl}$ of $h$, the field strengths $H_3$, $F_2$, $F_4$, and the dilaton gradient $\nabla_i\phi$, each with any number of covariant derivatives. The value of $\rho$ at $x_0$ enters only through $\rho F_2$ and $\rho^{-1}H_3$, which are the frame components of the curvature of $C_1$ and of $G_4$, respectively, after $z$ is rescaled. We therefore set $\rho(x_0)=1$ and restore the factor $\rho^{n(F_2)-n(H)}$ at the end, where $n(X)$ counts the letters of type $X$.

The coordinates are fixed up to a rotation of the frame at $x_0$, so $\mathcal J_8$ is a rotation-invariant polynomial in the jets. It is therefore a linear combination of full contractions of products of letters, contracted with $\delta^{AB}$'s only (parity even) or with one $\epsilon_{10}$ (parity odd). To measure the size of a letter, count $R$ as two, $H_3$, $F_2$ and $F_4$ as one each, $\nabla\phi$ as one, and each further derivative as one. Every term has total size eight, so it has at most eight letters, and
\begin{equation}
\mathcal J_8=\sum_{n=1}^{8}\sum_i c_{n,i}\,\rho^{\,n(F_2)-n(H)}\,\mathcal O_{n,i}\,,
\label{eq:J8basis}
\end{equation}
where, for each $n$, the $\mathcal O_{n,i}$ form a basis of the contractions with $n$ letters, chosen below. Expanding the $89{,}966$ terms of \eqref{eq:J8} into contractions of jets and simplifying them symbolically to the form \eqref{eq:J8basis} would be very costly. We instead determine the coefficients $c_{n, i}$ by evaluating both sides of \eqref{eq:J8basis} on numerical jets, and solving for the coefficients $c_{n, i}$ that reproduce them.

We now discuss how to construct the basis $\mathcal{O}_{n, i}$. For each $n$, consider all scalar monomials made of $n$ letters with eight derivatives in total. We regard two monomials as the same if they differ only by relabeling dummy indices or by the symmetries of the individual letters, such as $R_{ijkl}=-R_{jikl}$. However, the leftover monomials are still not linearly independent. This is because they are related by the Bianchi identities $R_{i[jkl]}=0$, $\nabla_{[i}R_{jk]lm}=0$, $dH_3=0$ and $dF_2=0$ and their derivatives, and because any tensor antisymmetric in eleven indices vanishes. For instance, $R_{ijkl}R_{ikjl}=\frac12R_{ijkl}R_{ijkl}$. For the $\mathcal O_{n, i}$ in \eqref{eq:J8basis} we choose a maximal linearly independent set of monomials. To make the choice unique, we put the monomials in a fixed order and go through them in that order, keeping a monomial if it is linearly independent of the monomials kept before it. 

The order is as follows. First come the monomials in which no letter contains a Ricci tensor or Ricci scalar, $\nabla^2\phi$, a divergence $\nabla^iX_{i\cdots}$ of $X=H_3,F_2,F_4$, or two contracted derivatives acting on the same letter. All other monomials come after them. Within each group, monomials with fewer derivatives on their most differentiated letter come first. Then come those with fewer derivatives in total on $R$, $H_3$, $F_2$ and $F_4$. Any remaining ties are broken by a fixed alphabetical order of the written monomials.\footnote{In practice, we found the independent monomials numerically, by evaluating all monomials on the random jets described below and row-reducing the resulting numbers. In every sector, their number agrees with a group-theory count of the $O(10)$ invariants built from the jets.}

We do not use the commutator $[\nabla_i,\nabla_j]$, which gives a factor of $R$, or the Bianchi identity $dF_4=H_3\wedge F_2$, because they relate monomials with different numbers of letters. Thus $\nabla_i\nabla_jX$ and $\nabla_j\nabla_iX$ count as different, with the derivatives in the order in which they appear in \eqref{eq:J8}. Then \eqref{eq:J8basis} holds exactly on any background, with unique coefficients. We call it the off-shell form of the action. It contains $450{,}567$ basis monomials in $382$ sectors, where a sector is a choice of letters and a parity.

We fix the coefficients by evaluating both sides of \eqref{eq:J8basis} on $N_n$ random jets $J_k$ (with $N_n$ the number of basis monomials with $n$ letters), that is, random values of the letters satisfying their symmetries and the Bianchi identities. The $n$-letter part $J_8^{(n)}$ of $\mathcal J_8$ is the coefficient of $t^n$ when every letter is rescaled by $t$. This gives the linear system
\begin{equation}
\sum_{i=1}^{N_n}c_{n,i}\,\mathcal O_{n,i}(J_k)=\mathcal J_8^{(n)}(J_k)\,,\qquad k=1,\dots,N_n \,,
\end{equation}
which has a unique solution since the $\mathcal O_{n,i}$ are linearly independent. We solve it exactly, working modulo large primes and reconstructing the rational coefficients, and check the result on further jets.

The off-shell density can still be changed by total derivatives and by field redefinitions, which remove terms proportional to the two-derivative field equations. We therefore also give the action in a smaller basis of monomials that are independent modulo total derivatives, the two-derivative field equations together with $dF_4=H_3\wedge F_2$, and commutators of covariant derivatives. These relations never lower the number of letters; for example, $R_{ij}=\frac23\nabla_i\nabla_j\phi+\dots$, where the dots have two letters. We therefore reduce the terms with one letter first, then two, and so on, carrying the terms with more letters to the later steps. In the on-shell basis, at most two derivatives act on any letter, and at most one acts on $R$. Every coefficient is fixed uniquely. The numbers of basis monomials and of nonzero coefficients are
\begin{center}
\begin{tabular}{l|rrrrrrrr|r}
letters $n$ & 1 & 2 & 3 & 4 & 5 & 6 & 7 & 8 & total\\\hline
basis operators & 0 & 0 & 0 & 245 & 4{,}953 & 29{,}838 & 49{,}482 & 24{,}337 & 108{,}855\\
nonzero coefficients & 0 & 0 & 0 & 137 & 3{,}639 & 28{,}216 & 49{,}253 & 24{,}314 & 105{,}559
\end{tabular}
\end{center}
With one to three letters, everything reduces to zero, as expected for an $\alpha'^3$ correction. At four letters, the pure-metric part of $\mathcal J_8$ is $\frac1{16}{\cal R}^4$ (with Euclidean $\epsilon_{10}$), which by \eqref{J8LIIA} reproduces the known tree-level ${\cal R}^4$ term in \eqref{eq:Sstring}. The supplementary \href{https://github.com/victorivo4/alpha3-bosonic-action}{GitHub} repository lists the basis of every sector and the coefficient of each basis operator. This form of the action holds only on solutions of the two-derivative equations. On a solution, it differs from the off-shell form by a total derivative. Note that in both forms, curvatures, covariant derivatives and index contractions are those of the metric $h$ of \eqref{eq:11d_back}.

\section{Type IIB action from supersymmetry and string amplitudes}
\label{sec:iib}

We now derive the type IIB effective action at ${\cal O}(\alpha'^3)$, following the second method outlined in the Introduction. By general arguments, supersymmetry and factorization determine all tree amplitudes at this order from the four-point amplitude \eqref{eq:A4}~\cite{Wang:2015jna, Wang:2015aua}, so determining the remaining contact interactions requires, a priori, no superstring input beyond the expansion \eqref{fexp}. 
Nonetheless, we take a shortcut and determine these contact coefficients uniquely by matching an ansatz for the effective action to the string amplitudes. 

Since the operators in \eqref{eq:R4sum} contain at most eight letters, this gives the complete tree-level Lagrangian for the bosonic fields, as an explicit polynomial in the supergravity fields and their derivatives with exact rational coefficients. In Section~\ref{sec:iib-strings}, we set up the ansatz and fix its coefficients. In Section~\ref{sec:iib-zeros}, we derive the selection rules that set some of them to zero, specify the scheme to fix field-redefinition ambiguities, and discuss the remaining zeros. In Section~\ref{sec:iib-tduality}, we derive the same action a second time, from the type IIA action
of Section~\ref{sec:iia} by T-duality, and in Section~\ref{sec:iib-LM}, we compare with a conjecture of Liu and
Minasian~\cite{Liu:2019ses}.
We provide the detailed result in the supplementary \href{https://github.com/victorivo4/alpha3-bosonic-action}{GitHub} repository.

\subsection{Contact coefficients from string amplitudes}\label{sec:iib-strings}

As in the type IIA case, we first construct a general ansatz for all operators with four to eight letters in \eqref{eq:R4sum}, namely the curvature $R$, and the field strengths $P$, $G$, $F_5$, their complex conjugates and their covariant derivatives. Here, with the axio-dilaton $\tau=C_0+ie^{-\phi}$, $H=dB$ and $F_3=dC_2$,
\begin{equation}\label{eq:PGdef}
P=\frac{i\,d\tau}{2\tau_2}\,,\qquad G=\frac{F_3-\tau H}{\sqrt{\tau_2}}\,,\qquad F_5=dC_4-\tfrac12C_2\wedge H+\tfrac12B\wedge F_3=\star F_5\,,
\end{equation}
where $P$ and $G$ carry the dilaton factors described below \eqref{eq:R4sum}. Under the $U(1)$ R-symmetry of type IIB supergravity, $P$ has charge $2$, $G$ charge $1$, and $F_5$ and the curvature charge $0$, and the conjugates carry the opposite charge. We note that this $U(1)$ is broken by the effective action at ${\cal O}(\alpha'^3)$, but it will still be useful to organize the terms according to their $U(1)$ charges $q$.

In these variables, the two-derivative Lorentzian action in Einstein frame is
\begin{equation}\label{eq:IIBsugra}
\begin{split}
S_{\rm sugra}^{\rm IIB}&=\frac{1}{2\kappa_{10}^2}\int d^{10}x\sqrt{-g}\,\Bigl(R-2P_\mu\bar P^\mu-\frac{1}{12}G_{\mu\nu\rho}\bar G^{\mu\nu\rho}-\frac{1}{4\cdot5!}F_{5\,\mu_1\cdots\mu_5}F_5^{\mu_1\cdots\mu_5}\Bigr) \\ &\quad -\frac{i}{8\kappa_{10}^2}\int C_4\wedge G\wedge\bar G\,,
\end{split}
\end{equation}
where the self-duality of $F_5$ is imposed on the field equations. 

The ansatz for the eight-derivative interactions is a basis of on-shell operators, which are independent up to integration by parts, the leading-order equations of motion, commutators of covariant derivatives, Bianchi identities, the self-duality $F_5=\star F_5$, and the tensor identities specific to ten dimensions (e.g. the vanishing of an antisymmetrization over eleven indices). 
Since type IIB is chiral, there are parity-odd operators among the interactions, contracted with one $\epsilon_{10}$. We organize this basis into sectors of fixed degree in each letter. Table~\ref{tab:numterms} lists the number of operators for each number of letters.

\begin{table}[t]
\centering
\begin{tabular}{cccccc}
\hline
Letters $n$ & Sectors & \begin{tabular}[c]{@{}c@{}}Lorentz\\invariants\end{tabular} & \begin{tabular}[c]{@{}c@{}}Removed by\\symmetry\end{tabular} & \begin{tabular}[c]{@{}c@{}}Zero in\\our scheme\end{tabular} & \begin{tabular}[c]{@{}c@{}}Reduced\\invariants\end{tabular} \\
\hline
4 & 13 & 146 & 2 & 0 & 144 \\
5 & 43 & 5,391 & 23 & 35 & 5,333 \\
6 & 88 & 36,354 & 25 & 98 & 36,231 \\
7 & 120 & 62,463 & 6 & 37 & 62,420 \\
8 & 116 & 30,810 & 0 & 12 & 30,798 \\
\hline
Total & 380 & 135,164 & 56 & 182 & 134,926 \\
\hline
\end{tabular}
\caption{Number of operators in the bosonic type IIB $\alpha'^3$ action at each number of letters. The second column counts a sector and its complex conjugate as one sector. The third column counts the independent on-shell operators in the sectors with $U(1)$ charge $|q|\le2(n-4)$ and even total degree in $G$ and $\bar G$, the fourth those in sectors removed by worldsheet parity $\Omega$ (equivalently by $(-1)^{F_L}$), which flips the sign of $F_5$, the fifth those in sectors whose contact terms vanish in our scheme choice. The last column lists the minimal basis after these reductions. The second column leaves out the five sectors that worldsheet parity removes, whereas the third column includes their 56 operators.}
\label{tab:numterms}
\end{table}

We fix the $n$-letter coefficients by matching the $n$-point amplitude, after subtracting the exchange diagrams of the operators with fewer letters. Rather than computing these diagrams one by one, we use that the classical solutions of the action encode the tree amplitudes, known as the perturbiner method \cite{Rosly:1996vr,Rosly:1997ap,Selivanov:1997aq,Selivanov:1997ts,Rosly:1998vm,Selivanov:1998hn,Mafra:2015vca,Mizera:2018jbh}.  Here the relevant perturbiner solves the two-derivative supergravity field equations as a formal series in the plane waves of the $n$ external particles,\footnote{A technical point is that for massless theories, the polarizations need to obey the formal nilpotency condition $\epsilon_r^2=0$~\cite{Selivanov:1999as}.} 
\begin{equation}\label{eq:perturbiner}
\varphi^{\rm IIB}(x)=\sum_{r=1}^n\epsilon_r\,e^{ik_r\cdot x}+\sum_{|I|\geq2}\varphi_I\,e^{ik_I\cdot x}\,,\quad k_I=\sum_{r\in I}k_r\,,\quad 0=\sum_{r=1}^n k_r\,,
\end{equation}
where $\varphi^{\rm IIB}$ denotes collectively all fields in type IIB supergravity, $\epsilon_r$ and $k_r$ are the polarization and null momentum of the $r$-th particle, and the second sum runs over the subsets $I$ of at least two plane waves. The two-derivative field equations fix the coefficients $\varphi_I$, known as Berends--Giele currents~\cite{Berends:1987me}, recursively in $|I|$, which encode the tree amplitudes at the leading derivative order. 
 
To the first subleading order, the correction to the action changes the amplitude simply by its evaluation on the two-derivative solution $\varphi^{\rm IIB}$. For a scalar operator ${\cal O}$, we write $[{\cal O}[\varphi^{\rm IIB}]]_{1\cdots n}$ for the term linear in each external wave in the density $(\sqrt{g}\,e^{-3\phi/2}{\cal O})[\varphi^{\rm IIB}]$. With the overall constant in \eqref{eq:Sstring} stripped off, the order-$\alpha'^3$ amplitude is then $[L^{{\cal R}^4}_{\rm IIB}[\varphi^{\rm IIB}]]_{1\cdots n}$, with $L^{{\cal R}^4}_{\rm IIB}$ given by \eqref{eq:R4sum}. Here the $n$-letter operators ${\cal O}^{(n)}_i$ give contact terms with the unknown coefficients $c^{(n)}_i$. The operators with fewer letters, collected in $L^{{\cal R}^4,(<n)}_{\rm IIB}$, contribute through the nonlinear terms of $\varphi^{\rm IIB}$, which give the exchange diagrams (Figures~\ref{fig:five-point-exchange} and~\ref{fig:six-point-subtraction}). Since we proceed by induction in the number of letters $n$ starting with $n=4$, they are already known. Matching to the string amplitude gives
\begin{equation}\label{eq:linear}
\sum_i c^{(n)}_i\bigl[{\cal O}^{(n)}_i[\varphi^{\rm IIB}]\bigr]_{1\cdots n}=\mathcal M_n\big|_{\alpha'^3}-\Bigl[L^{{\cal R}^4,(<n)}_{\rm IIB}[\varphi^{\rm IIB}]\Bigr]_{1\cdots n},
\end{equation}
where $\mathcal M_n|_{\alpha'^3}$ is the $\alpha'^3$ term of the tree-level string amplitude, computed in Appendix~\ref{app:strings}. Supersymmetry enters in three ways: it fixes the four-point couplings through \eqref{eq:A4}; sectors with $U(1)$ charge $|q|>2(n-4)$ are absent \cite{Boels:2012zr,Wang:2015jna,Green:2019rhz}; in the sectors of maximal $U(1)$ charge $|q|=2(n-4)$, we replace $\mathcal M_n|_{\alpha'^3}$ by the amplitudes of the charged supervertices (providing a cross check), whose coefficients follow from that of \eqref{eq:A4} by derivatives with respect to the axio-dilaton~\cite{Boels:2012zr,Wang:2015aua,Green:2019rhz,Liu:2022bfg}. 

We solve the linear system \eqref{eq:linear} one sector (see Table~\ref{tab:numterms}) at a time, choosing external states that each excite a single letter, and evaluate both sides exactly at rational kinematics, modulo several large primes. With enough kinematic points, the solution is unique.\footnote{Note that $\epsilon_{10}\epsilon_{10}R^4$ does not contribute a four-point vertex on shell but does so at five points, and the five-graviton amplitude confirms its coefficient in \eqref{eq:R4def}.} We then reconstruct the rational coefficients using the method of \cite{vonManteuffel:2014ixa,Peraro:2016wsq}. Since the operators with fewer letters enter the exchange diagrams off shell, the coefficients depend on the choice of their field-redefinition scheme, which we specify in Section~\ref{sec:iib-zeros}. 

\begin{figure}[ht]
\centering
\begin{tikzpicture}[
    font=\small,
    graviton/.style={semithick,decorate,
      decoration={snake,amplitude=.57pt,segment length=4.5pt}}
  ]
  \coordinate (contact) at (0,0);
  \node at (0,1.35) {$V_5$};
  \foreach \i in {1,...,5} {
    \pgfmathsetmacro{\legangle}{108+72*(\i-1)}
    \draw[graviton] (contact) -- (\legangle:.95);
    \node at (\legangle:1.20) {$k_{\i}$};
  }
  \draw[semithick,fill=white] (contact) circle[radius=2pt];

  \begin{scope}[xshift=4.05cm]
    \coordinate (r4) at (0,0);
    \coordinate (cubic) at (1.50,0);
    \node at (.75,1.35) {$V_4$};
    \draw[graviton] (r4) -- (-1.15,.69) node[left] {$k_1$};
    \draw[graviton] (r4) -- (-1.35,0) node[left] {$k_2$};
    \draw[graviton] (r4) -- (-1.15,-.69) node[left] {$k_3$};
    \draw[graviton] (r4) -- (cubic);
    \draw[graviton] (cubic) -- (2.60,.58) node[right] {$k_5$};
    \draw[graviton] (cubic) -- (2.60,-.58) node[right] {$k_4$};
    \node[above=3pt] at (.75,0) {$k_4+k_5$};
    \draw[semithick,fill=white] (r4) circle[radius=2pt];
    \fill (cubic) circle[radius=1.65pt];
    \node[right] at (2.99,0) {$+\,$permutations};
  \end{scope}
\end{tikzpicture}
\vspace{-4pt}
\caption{Representative diagrams for the type IIB five-graviton tree amplitude at order $\alpha'^3$. We show both the 4-pt and 5-pt contact terms that are present at $\alpha'^3$ (represented by an open circle), and a 3-pt vertex from two-derivative supergravity (filled circle). To determine the new 5-pt interaction, we subtract the exchange diagram, see \eqref{eq:linear}.}
\label{fig:five-point-exchange}
\vspace{6pt}
\begin{tikzpicture}[
    font=\small,
    graviton/.style={semithick,decorate,
      decoration={snake,amplitude=.54pt,segment length=4.2pt}},
    correction/.style={circle,draw,semithick,fill=white,inner sep=1.9pt},
    sugra/.style={circle,fill=black,inner sep=1.65pt}
  ]
  \node at (.50,1.07) {$V_6$};
  \begin{scope}[xshift=.5cm]
    \foreach \legangle in {0,60,...,300} {
      \draw[graviton] (0,0) -- (\legangle:.98);
    }
    \node[correction] at (0,0) {};
  \end{scope}

  \node at (6.72,1.07) {$V_5$};
  \begin{scope}[xshift=6cm]
    \foreach \y in {-.72,-.26,.26,.72} {
      \draw[graviton] (0,0) -- (-1.08,\y);
    }
    \draw[graviton] (0,0) -- (1.42,0);
    \foreach \y in {-.66,.66} {
      \draw[graviton] (1.42,0) -- (2.52,\y);
    }
    \node[correction] at (0,0) {};
    \node[sugra] at (1.42,0) {};
    \node[right] at (2.74,0) {$+\,$permutations};
  \end{scope}

  \begin{scope}[yshift=-2.86cm]
    \node at (5.30,1.09) {$V_4$};
    \foreach \y in {-.64,0,.64} {
      \draw[graviton] (0,0) -- (-1.08,\y);
      \draw[graviton] (1.26,0) -- (2.34,\y);
    }
    \draw[graviton] (0,0) -- (1.26,0);
    \node[correction] at (0,0) {};
    \node[sugra] at (1.26,0) {};
    \node at (2.85,0) {$+$};

    \begin{scope}[xshift=4.45cm]
      \foreach \y in {-.64,.64} {
        \draw[graviton] (0,0) -- (-.97,\y);
        \draw[graviton] (2.04,0) -- (3.01,\y);
        \draw[graviton] (1.02,0) -- (1.02,\y);
      }
      \draw[graviton] (0,0) -- (1.02,0);
      \draw[graviton] (1.02,0) -- (2.04,0);
      \node[sugra] at (0,0) {};
      \node[correction] at (1.02,0) {};
      \node[sugra] at (2.04,0) {};
    \end{scope}
    \node at (7.96,0) {$+$};

    \begin{scope}[xshift=9.55cm]
      \foreach \y in {-.64,0,.64} {
        \draw[graviton] (0,0) -- (-.97,\y);
      }
      \foreach \y in {-.64,.64} {
        \draw[graviton] (2.04,0) -- (3.01,\y);
      }
      \draw[graviton] (1.02,0) -- (1.02,.64);
      \draw[graviton] (0,0) -- (1.02,0);
      \draw[graviton] (1.02,0) -- (2.04,0);
      \node[correction] at (0,0) {};
      \node[sugra] at (1.02,0) {};
      \node[sugra] at (2.04,0) {};
    \end{scope}

    \node at (5.30,-1.01) {$+\,$permutations};
  \end{scope}
\end{tikzpicture}
\vspace{-4pt}
\caption{Six-point tree diagrams at order $\alpha'^3$, with the same vertex notation as in Figure~\ref{fig:five-point-exchange}. We subtract the 4-pt and 5-pt contact interactions to determine the new vertex $V_6$.}
\label{fig:six-point-subtraction}
\end{figure}

\subsection{Symmetry constraints and scheme choice}\label{sec:iib-zeros}
Two discrete symmetries of perturbative type IIB string theory further restrict the operators in the ansatz for the eight-derivative action (Table~\ref{tab:numterms}). The first symmetry is the worldsheet parity $\Omega$, 
\ie 
P\to\bar P\,,\quad G\to\bar G\,,\quad  F_5\to-F_5\,,
\fe 
and the second is the left-moving spacetime fermion number $(-1)^{F_L}$, which flips all Ramond--Ramond potentials,
\ie \label{eq:FL}
P \to\bar P\,,\quad G\to -\bar G\,,\quad  F_5\to-F_5\,.
\fe 
These symmetries map each sector to its complex conjugate, so the coefficients of a sector determine those of its conjugate.
Note that the product $\Omega (-1)^{F_L}$ is the nontrivial element of the center of the duality group $SL(2,\mathbb Z)$ of type IIB string theory, so it immediately constrains every interaction to be even in the total degree of $G$ and $\bar G$ (third column of Table~\ref{tab:numterms}). In the sectors built from $F_5$ and the curvature alone, worldsheet parity $\Omega$ further removes the terms odd in $F_5$, 56 operators in total (fourth column of Table~\ref{tab:numterms}).

A field redefinition shifts the eight-derivative action by terms proportional to the two-derivative equations of motion. We fix this freedom completely by choosing an off-shell representative for each operator that enters the exchange diagrams (i.e. each operator with fewer than eight letters). For the operators that contain $P$ or $G$, it is a specific monomial in the letters, with covariant derivatives acting on single letters and the index contractions listed in the supplementary \href{https://github.com/victorivo4/alpha3-bosonic-action}{GitHub} repository, for example $R_{abcd}R_{ef}{}^a{}_gP_h\bar P^cG^{fhb}\bar G^{deg}$. For the terms involving only the metric and $F_5$, we use the scheme of~\cite{Paulos:2008tn}, in the corrected form of~\cite{Melo:2020amq}, which we have checked independently. In this scheme, the terms of \eqref{eq:R4sum} that involve only the metric and $F_5$ are
\begin{equation}\label{eq:W5}
L^{{\cal R}^4}_{\rm IIB}\Big|_{g,F_5}=768\,{\rm Re}\,{\cal W}(C,{\cal T})\,,\quad {\cal T}_{abc,def}=\Pi\Bigl(i\nabla_aF_{5\,bcdef}+\tfrac1{16}\bigl(F_{5\,abcmn}F_{5\,def}{}^{mn}-3F_{5\,abfmn}F_{5\,dec}{}^{mn}\bigr)\Bigr)\,,
\end{equation}
where $C$ is the Weyl tensor, $\Pi$ antisymmetrizes each triple of indices and symmetrizes under their exchange, and ${\cal W}$ is the quartic polynomial in $C$ and ${\cal T}$ of~Table I in \cite{Melo:2020amq}, normalized so that $768\,{\cal W}(C,0)$ is the combination $t_8t_8C^4-\frac18\epsilon_{10}\epsilon_{10}C^4$ of \eqref{eq:R4def}. On shell, the Weyl tensor differs from the Riemann tensor by terms with $F_5^2$, so \eqref{eq:W5} contains ${\cal R}^4$ together with couplings with up to degree eight in $F_5$. 

In this scheme, the operators with fewer letters alone reproduce the string amplitude in 13 sectors, with 182 operators, so their contact terms vanish, as indicated in Table~\ref{tab:numterms}. Up to complex conjugation, these sectors are built from $F_5$, the curvature and $\bar P$, except one that also contains a single $P$. Unlike the selection rules, these zeros depend on the scheme.

\subsection{T-duality check}\label{sec:iib-tduality}

Type IIA string theory on a circle of radius $R_y$ is T-dual to type IIB string theory on a circle of radius $\alpha'/R_y$~\cite{Dai:1989ua,Dine:1988nrl}. 
It suffices to consider massless external states with zero circle momentum and winding, related by the Buscher rules~\cite{Buscher:1987sk,Buscher:1987qj,Bergshoeff:1995as,Hassan:1999bv}. For $n\le8$, momentum conservation leaves at most seven independent spatial momenta in nine spatial dimensions. For any real ten-dimensional scattering configuration, we can therefore choose the circle along a direction $y$ with $k_r^y=0$ for every leg. A polarization can point along $y$ since $y$ is transverse to every momentum. In particular, T-duality exchanges the metric and $B$-field polarizations with one $y$ index.

On a circle of string-frame radius $R_y$, an external zero mode with polarization $\epsilon_r$ has wavefunction $\epsilon_r e^{ik_r\cdot x}/\sqrt{2\pi R_y}$. Each leg contributes $(2\pi R_y)^{-1/2}$ from its normalized wavefunction along the circle. After the circle integral, the nine-dimensional tree amplitude is $(2\pi R_y)^{1-n/2}$ times the ten-dimensional one at $k_r^y=0$, with momentum delta functions stripped. Combining this factor with the tree coupling $g_s^{n-2}$ gives $(g_s/\sqrt{2\pi R_y})^{n-2}$, the same on the dual circle because the Buscher rules send $g_s\to g_s\sqrt{\alpha'}/R_y$. T-duality therefore equates the ${\cal O}(\alpha'^3)$ amplitudes obtained by evaluating the two actions on their respective two-derivative perturbiners,
\begin{equation}\label{eq:tdual}
\bigl[L^{{\cal R}^4}_{\rm IIB}[\varphi^{\rm IIB}]\bigr]_{1\cdots n}=\bigl[L^{{\cal R}^4}_{\rm IIA}[\varphi^{\rm IIA}]\bigr]_{1\cdots n},
\end{equation}
where the brackets extract the term linear in each external plane wave from the respective Lagrangian densities, as in Section~\ref{sec:iib-strings}. In the notation of Section~\ref{sec:iia}, the type IIA density is
\begin{equation}
\sqrt{g}\,e^{-3\phi/2}\,L^{{\cal R}^4}_{\rm IIA}=16\,\sqrt{h}\,\rho^{-2}\,{\cal J}_8\,,\qquad h_{\mu\nu}=e^{-\phi/6}g_{\mu\nu}\,,
\end{equation}
where $g$ is the Einstein-frame metric of \eqref{eq:Sstring} and the factor of 16 is the ratio of the prefactors of \eqref{eq:Sstring} and \eqref{eq:J8}. We reduce an eleven-dimensional supergravity perturbiner on the M-theory circle using \eqref{eq:11d_back} to obtain $\varphi^{\rm IIA}$, then apply the Buscher rules along the T-duality circle to obtain $\varphi^{\rm IIB}$ of \eqref{eq:perturbiner}.\footnote{At order $\alpha'^3$ a correction to the Buscher map enters through the first variation of the two-derivative action. The bulk term vanishes on the perturbiner by the leading field equations, and the total derivative drops out by momentum conservation (see \cite{Garousi:2020gio} on $\alpha'$ corrections to the Buscher map).} These equations are not only a partial check: imposed at every $n$ from 4 to 8 on the ansatz \eqref{eq:R4sum}, they determine all coefficients of the type IIB action uniquely, from the type IIA action alone, and in every sector the solution coincides with the one obtained from string amplitudes in Section~\ref{sec:iib-strings}.\footnote{We evaluate both sides of \eqref{eq:tdual} exactly at rational kinematic points, modulo large primes; the resulting linear equations have rank equal to the number of unknowns. The four-Riemann part of $\epsilon_{10}\epsilon_{10}R^4$, which has no four-point amplitude, is fixed by the five-graviton equations. The two solutions agree as exact rational numbers or at every prime used.}

As a further consistency check, we also compare each action with the corresponding string amplitudes of Appendix~\ref{app:strings}, evaluating the action exactly and the string amplitudes numerically at random kinematics. The IIA action obtained in Section~\ref{sec:iia} from the M-theory one-loop determinant reproduces the four- through eight-point amplitudes for all external states tested, with no coefficients fitted to IIA string data.

\subsection{Confirming a conjectured parity-odd coupling in type IIB}\label{sec:iib-LM}

Guided by ideas from generalized geometry and T-duality, Liu and Minasian~\cite{Liu:2013dna} predicted parity-odd one-loop couplings of the type IIA $B$-field to the metric, such as $H^2(\nabla H)R^2$. In the T-dual type IIB theory, they later used $SL(2,\mathbb Z)$ duality to predict a parity-odd tree-level coupling $F_3^2R^3$ of two Ramond--Ramond three-form field strengths to three curvatures~\cite{Liu:2019ses}. Here we confirm the IIB prediction. To explain its origin, we first recall the closely related IIA result, which is also established directly in our forthcoming work~\cite{Herderschee:OneLoopIIA}.

In type IIA, the proposed nonlinear completion of the topological $B\wedge X_8$ coupling incorporates the NS flux $H=dB$ as torsion in the string-frame spin connection~\cite{Liu:2013dna},
\ie\label{eq:torsionX8}
B\wedge X_8(\omega) \ \longrightarrow\ \tfrac12 B\wedge\bigl[X_8(\Omega_+)+X_8(\Omega_-)\bigr]\,,
\fe
where $\Omega_\pm\equiv\omega\pm\tfrac12{\cal H}$, $\omega$ is the Levi--Civita spin connection and ${\cal H}^a{}_b=H^a{}_{b\mu}\,dx^\mu$ is a matrix-valued one-form with orthonormal frame indices $a,b$. The sum is even in $H$, so \eqref{eq:torsionX8} contains only odd powers of $B$. After integration by parts, the additional couplings are schematically $H^2(\nabla H)R^2$, $H^2(\nabla H)^3$, $H^4(\nabla H)R$ and $H^6\nabla H$. Up to field redefinitions and total derivatives, \eqref{eq:torsionX8} gives the complete one-loop parity-odd interaction of the metric and $B$ at order $\alpha'^3$ as is established in \cite{Herderschee:OneLoopIIA}.

To pass to type IIB, recall that the two terms in \eqref{eq:torsionX8} come from the odd--even and even--odd spin structures on the torus: worldsheet parity exchanges them and sends $H\to-H$, interchanging $\Omega_+$ and $\Omega_-$. The type IIB GSO projection reverses the relative sign in \eqref{eq:torsionX8}. In the absence of torsion, the two contributions to $B\wedge X_8(\omega)$ therefore cancel. With torsion, the difference of the two eight-forms is generically nonzero. It is exact because they represent the same characteristic class. In terms of the relative Chern--Simons form $X_7(\omega,H)$, the one-loop IIB coupling becomes \cite{Liu:2019ses}
\ie\label{eq:relativeX7}
\tfrac12 B\wedge\bigl[X_8(\Omega_+)-X_8(\Omega_-)\bigr]
=B\wedge dX_7(\omega,H) \xrightarrow{\text{integrate by parts}} -H\wedge X_7(\omega,H)\,.
\fe
We are interested in the one-loop $H^2R^3$ term in \eqref{eq:relativeX7}, which is related to $F_3^2R^3$ at tree level by $SL(2,\mathbb Z)$ duality~\cite{Liu:2019ses}. Since one factor of $H$ is already explicit above, we need only $X_7^{(1)}(\omega,H)$, the part of $X_7(\omega,H)$ linear in $H$. With $R^a{}_b$ the curvature two-form of $\omega$, we have explicitly
\begin{equation}\label{eq:X8linear}
X_8(\omega)={\rm tr}R^4-\tfrac14({\rm tr}R^2)^2\,,\qquad
X_7^{(1)}(\omega,H)=2\,{\rm tr}(R^3{\cal H})-\tfrac12\,{\rm tr}R^2\,{\rm tr}(R\,{\cal H})\,.
\end{equation}
In \eqref{eq:X8linear}, $X_8$ is normalized without the factor $1/(192(2\pi)^4)$ of~\cite{Liu:2013dna}. The $SL(2,\mathbb Z)$ completion of $H\wedge X_7^{(1)}(\omega,H)$ then predicts the tree-level coupling
\begin{equation}\label{eq:LM19}
L^{{\cal R}^4}_{\rm IIB}\supset-576\,e^{\phi}\star\bigl[(F_3-C_0H)\wedge X_7^{(1)}(\omega,F_3-C_0H)\bigr]\,,
\end{equation}
in the conventions of \eqref{eq:Sstring} with $\epsilon^{01\cdots9}=+1$.  
Our tree-level type IIB action reproduces the nonlinear coupling \eqref{eq:LM19}, including its coefficient, up to a metric field redefinition.\footnote{We also checked the parity-even tree amplitudes that probe $H^2R^3$ and $\nabla^2H^4R$ at five points~\cite{Liu:2019ses} and $H^4R^2$ at six points using our IIB action explicitly.}
More explicitly, using $G+\bar G=2e^{\phi/2}(F_3-C_0H)$ from \eqref{eq:PGdef}, we can compare \eqref{eq:LM19} directly with our action in the scheme of Section~\ref{sec:iib-zeros}. The parity-odd $G\bar G R^3$ terms agree exactly. In the $G^2R^3$ sector and its complex conjugate, the difference is proportional to the Ricci tensor. By the leading Einstein equation, removing this difference shifts the coefficients of $R^2G^2P\bar P$, $R^2G^3\bar G$, $R^2G^2F_5^2$ and their complex conjugates.

\section{Select applications}
\label{sec:applications}

In this section, we use the explicit form of the nonlinear bosonic completion of ${\cal R}^4$ in terms of supergravity fields to compute stringy corrections to holographic observables.
To leading order in $\alpha'$, the correction to the on-shell action is the eight-derivative action evaluated on the two-derivative solution, since the change of the solution does not contribute at this order, up to boundary terms.
We consider two main examples whose sphere partition functions are known exactly from supersymmetric localization: ABJM theory on a squashed three-sphere in type IIA (Section~\ref{sec:abjm-squashing}), and $\mathcal{N}=2^{*}$ super Yang--Mills theory on ${\rm S}^4$ in type IIB (Section~\ref{sec:N2star}).
In both examples, eight-derivative interactions with every number of fields from four to eight contribute, so the comparison tests the action beyond its four-point part.
Although the heat-kernel representation of~\cite{Herderschee:2026ygp}, discussed in Section~\ref{sec:iia-heat-kernel}, is sufficient in principle to compute such corrections, its numerical evaluation is often too costly on backgrounds with nontrivial flux.
The explicit action makes these computations tractable and enables direct comparisons between field-theory and gravity results.
Additional applications, such as the free energies of the ABJM black brane and of the ${\rm AdS}_5$ black brane, are provided in the supplementary \href{https://github.com/victorivo4/alpha3-bosonic-action}{GitHub} repository.

\subsection{Type IIA example: Leading $\alpha'$ correction to ABJM on a squashed ${\rm S}^{3}$}
\label{sec:abjm-squashing}

Here we compute the leading tree-level $\alpha'$ correction to the free energy
$F=-\log Z$ of massless ABJM theory \cite{Aharony:2008ug} on ${\rm S}^3_b$ at fixed rank $N$ and
Chern--Simons level $k$ and compare with the exact result from localization \cite{Kapustin:2009kz,Hama:2011ea,Imamura:2011wg,Hatsuda:2016uqa,Chester:2021gdw,Bobev:2025ltz}.

To this order, it suffices to evaluate the eight-derivative density $\mathcal J_8$ in \eqref{eq:J8basis} on the two-derivative
bulk solution. Appendix~\ref{app:abjm-squashing}
discusses the boundary conditions that justify this reduction.
We place ABJM theory on the squashed three-sphere ${\rm S}^3_b$ with metric~\cite{Martelli:2011fu} 
\begin{equation}\label{eq:abjm-boundary-metric}
 ds^2_{{\rm S}^3_b}=\frac{d\theta^2}{b^4\cos^2\theta+\sin^2\theta}
 +\cos^2\theta\,d\varphi_1^2+\frac{\sin^2\theta}{b^4}\,d\varphi_2^2\,.
\end{equation}
{Here $0\leq\theta\leq\pi/2$, and both $\varphi_1$ and $\varphi_2$ have period $2\pi$.
At $b=1$ we recover the round unit sphere. We take $b>1$, since exchanging
the two circles sends $b$ to $b^{-1}$ up to an overall rescaling of the metric.}
{To preserve supersymmetry, we also turn on a background $U(1)_R$ gauge field, as in~\cite{Martelli:2011fu}. In the gauge used below, its potential is}
\begin{equation}\label{eq:abjm-boundary-gauge}
 A^{(3)}=-\frac{1}{2}\sqrt{b^4\cos^2\theta+\sin^2\theta}\,
 \left(d\varphi_1-\frac{1}{b^2}\,d\varphi_2\right).
\end{equation}
For the ABJM theory, the leading $\alpha'$ correction to the planar free energy inferred from supersymmetric localization is~\cite{Bobev:2025ltz}
\begin{equation}\label{eq:abjm-squashed-alpha3}
 \Delta F_{\mathrm{loc}}(b)=\frac{\zeta(3)k^2}{8\pi^2}
 \left[1-\frac{(b-b^{-1})^2}{4}\right].
\end{equation}
At $b=1$, this is the $\zeta(3)$ term of the round-sphere free energy~\cite{Drukker:2010nc,Fuji:2011km,Marino:2011eh} and was recently reproduced from the effective action in gravity \cite{Kurlyand:2026cyz,Herderschee:2026ygp}.
The same result follows from the localization of the M-theory path integral proposed in~\cite{BenettiGenolini:2026kjy}, where it comes from the genus-zero part of the one-loop factor. The bulk localization formula of \cite{BenettiGenolini:2026kjy} is conjectural beyond two derivatives, so the comparison below also tests it at eight derivatives. More specifically, 
our goal is to reproduce this dependence on the squashing parameter directly from the ten-dimensional effective action.

The bulk solution dual to the boundary squashing has a simple geometric structure, deforming from the usual ${\rm AdS}_4\times \mathbb{CP}^3$ dual for $b=1$. We will work in the Euclidean signature in the following. For $b\neq 1$ the four-dimensional bulk metric $g_4$ is still that of Euclidean ${\rm AdS}_4$ in the solution of \cite{Martelli:2011fu}, where the boundary metric \eqref{eq:abjm-boundary-metric} is conformal to the round sphere, and the squashing enters only through a graviphoton $A$ with anti-self-dual field strength. The ten-dimensional solution follows by reducing the solution in eleven dimensions~\cite{Gauntlett:2007ma} on the M-theory circle in ${\rm S}^7/\mathbb{Z}_k$. Explicitly, the ten-dimensional string-frame metric appropriate for the boundary conditions is 
\begin{equation}
\begin{aligned}
 ds^2=\frac{R^3}{k}\Bigg\{
 &\frac14 g_4
 +\sum_{a=1}^4\left[
     \frac{dp_a^2}{4p_a}
     +p_a\left(d\alpha_a+\frac{q_a}{2}A\right)^2
   \right]-\left[\sum_{a=1}^4 p_a
             \left(d\alpha_a+\frac{q_a}{2}A\right)\right]^2
 \Bigg\},
\end{aligned}
\label{eq:abjm-string-metric}
\end{equation}
where the overall radius is fixed by $R^6=32\pi^2 Nk$ in units where $\alpha'$ is set to one and the dilaton is
constant $e^\phi=(R/k)^{3/2}$. 

Here $Z_a=\sqrt{p_a}\,e^{i\alpha_a}$ are homogeneous coordinates on the
$\mathbb{CP}^3$ base of the Hopf fibration on ${\rm S}^7/\mathbb{Z}_k$, normalized so that $\sum_a p_a=1$, with the overall phase fixed by $\alpha_4=0$.
In the ABJM theory, $Z_a$ correspond to the bifundamental chiral multiplets $(A_1,A_2,\bar B_1,\bar B_2)$ \cite{Aharony:2008ug} and the graviphoton $A$ is dual to the boundary R-symmetry, which acts on $Z_a$ with charges $(q_1,q_2,q_3,q_4)=(1,1,-1,-1)$, and extends \eqref{eq:abjm-boundary-gauge} into the bulk.

Although $g_4$ is just the metric of hyperbolic space, it is convenient to write it in the coordinates of \cite{Martelli:2011fu}, which are adapted to the graviphoton (which will take a simpler form) and to the boundary conditions \eqref{eq:abjm-boundary-metric} and \eqref{eq:abjm-boundary-gauge}. In these coordinates, ${\rm AdS}_4$ is a fibration of $T^2$, with angles $(\Psi,\Phi)$, over the semi-infinite strip $1<x<b^2$, $y>b^2$, with the conformal boundary at $y\to\infty$. Explicitly, with $g_4$ of unit radius,
\begin{equation}
\begin{aligned}
 g_4 &= \frac{dx^2}{X}+X(d\Psi+y^2d\Phi)^2
       +\frac{dy^2}{Y}+Y(d\Psi+x^2d\Phi)^2\,,\\
 X &= \frac{(x^2-1)(b^4-x^2)}{y^2-x^2}\,,\qquad
 Y = \frac{(y^2-1)(y^2-b^4)}{y^2-x^2}\,,\\
 A &= \frac{b^4-1}{2(x+y)}(d\Psi-xy\,d\Phi)\,,\qquad
 F_{\rm gp}=dA \,.
\end{aligned}\label{eq:abjm-graviphoton}
\end{equation}
To identify the conformal boundary, we set $x^2=b^4\cos^2\theta+\sin^2\theta$,
$\varphi_1=\Psi+b^4\Phi$ and $\varphi_2=b^2(\Psi+\Phi)$.
As $y\to\infty$, the metric induced by $y^{-2}g_4$ on slices of constant $y$
approaches \eqref{eq:abjm-boundary-metric} and $A$ approaches \eqref{eq:abjm-boundary-gauge}.  The periods of $\varphi_{1,2}$ fix the identifications of $(\Psi,\Phi)$, and the $\varphi_1$ circle shrinks smoothly on the edge $x=1$ of the strip and the $\varphi_2$ circle on the edges $x=b^2$ and $y=b^2$, so that the bulk is smooth.

{Defining $u=\sum_a q_a p_a$, the Euclidean field strengths are}
\ie\label{formFields}
 F_2 &= k\left[
          \sum_{a=1}^4 dp_a\wedge d\alpha_a
          +\frac12 du\wedge A+\frac12 u F_{\rm gp}
        \right]\,,\\
 H_3 &= -\frac{iR^3}{4k}\,F_{\rm gp}\wedge du\,,\\
 F_4 &= -\frac{3iR^3}{8}\,\varepsilon_4
        -\frac{iR^3}{4}\,F_{\rm gp}\wedge
         \left[
           \sum_{a=1}^4 q_a\,dp_a\wedge d\alpha_a
           -du\wedge\sum_{a=1}^4 p_a
                         \left(d\alpha_a+\frac{q_a}{2}A\right)
         \right]\,.
\fe
Here $F_0=0$, and $\varepsilon_4=(x^2-y^2)\,dx\wedge dy\wedge d\Psi\wedge d\Phi$
is the oriented volume form on ${\rm AdS}_4$. We write $dV_4$ for the corresponding
positive measure and $dV_6$ for the Fubini--Study measure on $\mathbb{CP}^3$.

 Since the squashing enters only through the graviphoton at the level of the bulk integrand, we isolate its dependence by rescaling $A\to\tau_A A$
at fixed $g_4$ and $b$. This preserves the two-derivative field
equations, because the stress tensor of an anti-self-dual field strength vanishes. The round background corresponds
to $\tau_A=0$ and the physical solution here to $\tau_A=1$. Since the bulk integrand is a local gauge invariant built from the curvature and the field strengths,\footnote{The Chern--Simons terms of type IIA, $B\wedge F_4\wedge F_4$ at two derivatives and $B\wedge X_8$ at one loop, are not part of the tree-level eight-derivative correction considered here.}  it depends on the graviphoton only through the field strength $F_{\rm gp}$ and its covariant derivatives. Furthermore, the reflection $(\Psi,\Phi)\to(-\Psi,-\Phi)$ in \eqref{eq:abjm-graviphoton} preserves the
orientation and the metric $g_4$ while sending $A\to-A$.
Therefore the eight-derivative correction is an even polynomial in $\tau_A$ of degree at most
eight. 
As we show below, the terms of order $\tau_A^4$ and $\tau_A^6$ are total derivatives with vanishing flux at infinity, and the term of order $\tau_A^8$ vanishes identically, so they do not contribute to the integral.  In the following, we first average over $\mathbb{CP}^3$ to reduce the integrand to contractions of $F_{\rm gp}$ and its covariant derivatives. Then we will use the specific property of $F_{\rm gp}$ that it is covariantly constant with respect to a Weyl transformed metric to further simplify the integrands. Eventually, the only dependence on $b$ arises at order $\tau_A^2$ and is given by the integral of the instanton density $F_{\rm gp}\wedge F_{\rm gp}$ on ${\rm AdS}_4$, which produces the final result \eqref{finalintegralabjm}.

\paragraph{Reducing the $\mathbb{CP}^3$ integral.}
At each point of ${\rm AdS}_4$, we expand the integral over $\mathbb{CP}^3$ as 
\begin{equation}
 \frac{6}{\pi^3}\int_{\mathbb{CP}^3}dV_6\,R^8\mathcal J_8
 =\sum_{n=0}^8 j_n(x,y)\,\tau_A^n.
 \label{eq:abjm-internal-average}
\end{equation}
We will argue that $j_n$ reduces to an integral over a single coordinate $u$, and furthermore, the integrand is a polynomial in $u$ of degree at most $n$.
{The angular shifts $d\alpha_a\to d\alpha_a+\tau_A q_a A/2$ leave the volume element unchanged. In homogeneous coordinates they amount to replacing $dZ$ by}
\begin{equation}
 DZ=dZ+\frac{i\tau_A}{2}A\,TZ,\qquad T=\operatorname{diag}(1,1,-1,-1)\,.
\end{equation}
The Fubini--Study part of the metric becomes $(DZ)^\dagger DZ-|Z^\dagger DZ|^2$. Under $Z\to UZ$ and $T\to UTU^\dagger$ with $U\in SU(4)$, we have $DZ\to UDZ$.
Since $\mathcal J_8$ is invariant under these simultaneous transformations, while $T^2=1$ and $Z^\dagger Z=1$, it depends on the coordinates of $\mathbb{CP}^3$ only through
\begin{equation}
 u=Z^\dagger TZ=(|Z_1|^2+|Z_2|^2)-(|Z_3|^2+|Z_4|^2).
\end{equation}
Since each power of $\tau_A$ brings one $T$ in both the metric and the fluxes, the coefficient of $\tau_A^n$ in $R^8\mathcal J_8$ is a polynomial in $u$ of degree at most $n$, and $j_n(x,y)$ requires only the moments $\langle u^m\rangle$ with $m\leq n$.

Integrating over the phases leaves the measure $6\,dp_1\,dp_2\,dp_3$
on the probabilities defined by $\sum_a p_a=1$, $p_a\geq 0$. At fixed $u$, the ranges of $p_1$ and $p_3$
have lengths $(1+u)/2$ and $(1-u)/2$, respectively. Integrating over both gives
\begin{equation}
 \langle u^n\rangle
 =\frac34\int_{-1}^1du\,(1-u^2)u^n
 =\begin{cases}
 \displaystyle\frac{3}{(n+1)(n+3)}, & n\text{ even},\\[4pt]
 0, & n\text{ odd}.
 \end{cases}
 \label{eq:abjm-cp3-moments}
\end{equation}

\paragraph{Eliminating derivatives of the graviphoton.}
Our eight-derivative correction in principle involves many complicated contractions of derivatives of field strengths $F, \nabla F, \nabla^2 F, \cdots$ (see \eqref{formFields}).
After averaging over $\mathbb{CP}^3$, the only nontrivial four-dimensional field that enters in the scalar invariants is the graviphoton. Since ${\rm AdS}_4$ has constant curvature, it remains to evaluate contractions of $F_{\rm gp}$ and its covariant derivatives, and the derivatives can be eliminated using a simple geometric fact. The conformally rescaled metric $\widehat g=g_4/(x+y)^2$ is locally $H^2\times {\rm S}^2$ with equal radii on the two factors and Kähler, and $F_{\rm gp}$ is proportional to its Kähler form, so that in this frame the graviphoton is a uniform anti-self-dual field
\begin{equation}
 \widehat\omega=\frac{1}{(x+y)^2}
 \left[dx\wedge(d\Psi+y^2d\Phi)+dy\wedge(d\Psi+x^2d\Phi)\right],
 \qquad
 F_{\rm gp}=-\frac{b^4-1}{2}\widehat\omega
 \quad(\tau_A=1).
\end{equation}
{Since the Kähler form is parallel with respect to $\widehat g$, we have $\widehat\nabla F_{\rm gp}=0$. The two Levi-Civita connections differ by terms linear in $v_\mu=\partial_\mu\log(x+y)$. Thus, in terms of the connection of $g_4$,}
\begin{equation}
\begin{aligned}
 \nabla_\lambda (F_{\rm gp})_{\mu\nu}
 &=-2v_\lambda (F_{\rm gp})_{\mu\nu}-v_\mu (F_{\rm gp})_{\lambda\nu}
  -v_\nu (F_{\rm gp})_{\mu\lambda}\\
 &\quad +(g_4)_{\lambda\mu}v^\rho (F_{\rm gp})_{\rho\nu}
  +(g_4)_{\lambda\nu}v^\rho (F_{\rm gp})_{\mu\rho}.
\end{aligned}
\end{equation}
{Differentiating once more gives terms of the form $(\nabla v)F_{\rm gp}$ and $v\nabla F_{\rm gp}$. Applying the same identity to the latter leaves only contractions of $(\nabla v)F_{\rm gp}$ and $vvF_{\rm gp}$. Repeating this step removes every derivative of $F_{\rm gp}$ in favor of $v$ and its derivatives.}

This limits the independent scalars at each order in $\tau_A$. The remaining derivatives either act on $F_{\rm gp}$, giving $v$ and its derivatives, or form the curvature of ${\rm AdS}_4$, which is constant. At order $\tau_A^6$ at most two derivatives remain, which can give a constant, $v^2$ or $\nabla\cdot v=2+v^2$, and at order $\tau_A^4$ at most four.
Writing $M=\nabla v$ and $f=(b^4-1)/[2(x+y)^2]$, so that $(F_{\rm gp})_{\mu\nu}(F_{\rm gp})^{\mu\nu}=4f^2$ at $\tau_A=1$, we find using the identities in Appendix~\ref{app:abjm-squashing} that
\begin{equation}
 \frac{j_4}{f^4}\in
 \operatorname{span}\{1,v^2,(v^2)^2,v\cdot Mv,\operatorname{tr}M^2\},
 \qquad
 \frac{j_6}{f^6}\in\operatorname{span}\{1,v^2\}.
\end{equation}
Fixing the linear coefficients by evaluating at five and two points of ${\rm AdS}_4$, respectively, we find that both terms are total divergences,
\begin{equation}
 j_4=\nabla\cdot\!\left[f^4(c_1v+c_2v^2 v+c_3Mv)\right],
 \qquad
 j_6=c_4\nabla\cdot(f^6v)=c_4 f^6(2-11v^2),
\end{equation}
{where Appendix~\ref{app:abjm-squashing} gives the constants $c_i$.
Both currents are smooth in the interior and have vanishing flux at infinity.
The divergence theorem therefore gives}
\begin{equation}\label{eq:abjm-vanishing-integrals}
 \int_{{\rm AdS}_4} j_4\,dV_4=\int_{{\rm AdS}_4} j_6\,dV_4=0.
\end{equation}
At order $\tau_A^8$ all eight derivatives are carried by the eight factors of $F_{\rm gp}$, so this term is $f^8$ times a coefficient that can be computed at a fixed point on ${\rm AdS}_4$ with constant anti-self-dual field strength. Before averaging over $\mathbb{CP}^3$, the coefficient is a polynomial of degree at most four in $u^2$, which vanishes at six distinct values of $u^2$ (Appendix~\ref{app:abjm-squashing}). Therefore,
\begin{align}
    j_8 = 0.
\end{align}

\paragraph{Computing the $\tau_A^2$ term.}
As shown above, $j_4,j_6,j_8$ do not contribute to the eight-derivative action.
{At $\tau_A=0$ the graviphoton vanishes and we recover the round-sphere solution. Thus $j_0=-442368$ as in Table~1 of~\cite{Herderschee:2026ygp}, and only the $\tau_A^2$ term contains any possible $b$ dependence. We now focus on this term.}

{At order $\tau_A^2$, the two factors of $F_{\rm gp}$ leave at most six derivatives. Using $dF_{\rm gp}=d\star F_{\rm gp}=0$, $\star_{g_4}F_{\rm gp}=-F_{\rm gp}$, and the constant curvature of ${\rm AdS}_4$, we can reduce all scalar contractions to}
\begin{equation}\label{eq:abjm-quadratic-basis}
 j_2\in\operatorname{span}\{f^2,\nabla^2 f^2,(\nabla^2)^2 f^2,(\nabla^2)^3 f^2\}.
\end{equation}
Only the first term contributes to the integral while the remaining terms are total divergences with vanishing flux at infinity. We derive this basis and determine the coefficients in Appendix~\ref{app:abjm-squashing}, obtaining
\begin{equation}
 \int_{{\rm AdS}_4}j_2\,dV_4=294912\int_{{\rm AdS}_4}f^2\,dV_4.
\end{equation}
Since $F_{\rm gp}$ is anti-self-dual, this is the integral of the instanton density, $\int f^2\,dV_4=-\frac12\int F_{\rm gp}\wedge F_{\rm gp}$. Using the graviphoton solution~\eqref{eq:abjm-graviphoton},
\begin{equation}
 \frac{\int_{{\rm AdS}_4} f^2\,dV_4}
      {\operatorname{Vol}_{\rm ren}({\rm AdS}_4)}
   =\frac38(b-b^{-1})^2\,.
 \label{eq:abjm-maxwell-integral}
\end{equation}
To remove the renormalized volume factor, which does not depend on $b$, we can compare to the result for the round ${\rm S}^3$, which is proportional to $j_0\operatorname{Vol}_{\mathrm{ren}}({\rm AdS}_4)$. Thus,
\begin{equation}
  \frac{\Delta F(b)-\Delta F(1)}{\Delta F(1)}
  = -\frac{(b-b^{-1})^2}{4} \,.
  \label{finalintegralabjm}
\end{equation}
Then importing the round ${\rm S}^3$ result for $\Delta F(b=1)$ from~\cite{Herderschee:2026ygp},
we thus reproduce the localization result~\eqref{eq:abjm-squashed-alpha3}
for all values of the squashing parameter $b$.

\paragraph{Other backgrounds including branched sphere and mass deformation.}
The same function of $b$ as in \eqref{eq:abjm-squashed-alpha3} also appears for another supergravity solution relevant for ABJM theory on the $n$-fold branched sphere, whose partition function computes its supersymmetric R\'enyi entropy. Thanks to supersymmetry, this partition function is identical to that on ${\rm S}^3_b$ at $b^2=n$~\cite{Nishioka:2013haa}. On general grounds, this is because such supersymmetric partition functions depend on the background geometry only through transversely holomorphic foliations (THFs) \cite{Closset:2012ru,Closset:2013vra} and 
the supersymmetric resolution of the branched sphere and ${\rm S}^3_b$ define equivalent THFs~\cite{Nishioka:2013haa,Huang:2014gca}.

The gravity dual for the ABJM theory on the resolved $n$-fold branched sphere, which is Weyl equivalent to ${\rm S}_n^1\times H^2$  with a circle of length $2\pi n$ in units of the $H^2$ radius, is a charged hyperbolic black hole~\cite{Nishioka:2014mwa,Huang:2014gca}. Evaluating our eight-derivative action explicitly on its 10d uplift \cite{Cvetic:1999xp,Gauntlett:2007ma} gives\footnote{In practice this was done by evaluating the bulk integral at discrete points of $n$ and fitting.}
\begin{equation}
    \frac{\Delta F(\sqrt{n})}{\Delta F(1)}=1-\frac{(n-1)^2}{4n},
\end{equation}
in agreement with \eqref{eq:abjm-squashed-alpha3} at $b^2=n$.

We also consider ABJM theory on the round sphere with a real mass for a flavor symmetry commuting with the 3d $\mathcal{N}=2$ supersymmetry.
Placing the theory on ${\rm S}^3$ preserving supersymmetry requires a choice of R-symmetry, under which the four bifundamental chiral multiplets $A_{1,2}$, $B_{1,2}$ of the ABJM theory~\cite{Aharony:2008ug} have R-charges $\Delta_a$, with $\sum_a\Delta_a=2$ so that the quartic superpotential has R-charge two. Note that the 3d ${\cal N}=2$ superconformal R-symmetry corresponds to $\Delta_a=1/2$. The supersymmetric partition function depends on the R-charges and the real masses only through holomorphic combinations of the two and a real mass enters as an imaginary part of the $\Delta_a$~\cite{Jafferis:2010un,Jafferis:2011zi}. 
For a single mass, $\Delta_a=\tfrac12(1+t,1+t,1-t,1-t)$ with $t=-im$, and the general field theory result of \cite{Bobev:2025ltz} gives without squashing ($b=1$),
\ie 
{\Delta F(1,t)\over \Delta F(1,0)}=1+t^2\,. 
\label{ABJMmassdeformation}
\fe

On the round sphere, the gravity dual of massive ABJM is the smooth solution of~\cite{Freedman:2013oja}, in which the mass sources bulk scalar fields.
On the boundary manifold ${\rm S}^1\times H^2$ instead, which is conformal to the round sphere with a great circle removed, the same holomorphy mentioned above makes the real mass equivalent to an imaginary flavor holonomy~\cite{Closset:2013vra}, and the dual is the black hole above at $n=1$~\cite{Hosseini:2019and}. We evaluate our eight-derivative action explicitly on the bulk backgrounds and confirm \eqref{ABJMmassdeformation}. In particular one needs to pay attention to potential finite boundary terms which are often needed for supersymmetry \cite{Freedman:2013oja}. 

The bulk evaluation is particularly clean for the black hole~\cite{Hosseini:2019and}, where the mass parameter $t$ enters only through the flavor holonomy and the bulk scalar fields (dual to operators in the boundary current multiplet which couples to the deformation) have no source, so that local boundary terms contribute no finite part, and we have verified \eqref{ABJMmassdeformation} by explicit evaluations.
On the smooth solution~\cite{Freedman:2013oja} instead, the mass deformation sources the bulk scalars linearly in $t$. Finite local boundary terms \cite{Freedman:2013oja} can shift the coefficient of $t^2$ but not any higher power, 
and  evaluating the bulk integral as a series in $t$, we find that the coefficients of all higher powers vanish.
Both results are in agreement with the localization formula \eqref{ABJMmassdeformation}. 

\paragraph{Four-dimensional supergravity interpretation}
 
Here we discuss the relation to the compact formulas of \cite{Hosseini:2019iad,Hristov:2021qsw} that capture the localization results for 3d ${\cal N}=2$ theories in terms of bulk effective actions, specifically prepotentials that include higher derivative interactions. In particular, we see certain universality in the dependence on the parameters of the supersymmetric background. 

On the squashed sphere, both the eight-derivative correction and the two-derivative action reduce to the same two integrals on ${\rm AdS}_4$, the renormalized volume and the instanton density of the graviphoton, which leads to the relation
\ie \label{eq:abjm-opposite}
 \frac{\Delta F(b)}{\Delta F(1)}=2-\frac{F(b)}{F(1)}\,,
\fe 
where $F(b)$ is the two-derivative free energy on ${\rm S}^3_b$. This universal squashing dependence also enters in the four-derivative correction in minimal gauged supergravity, which on any solution is a multiple of the two-derivative action plus a topological term~\cite{Bobev:2020egg}. 
The same relation holds for the branched sphere with $b^2=n$, and its analog in the mass parameter holds on the round sphere: $\Delta F(1,t)/\Delta F(1,0)=2-F(1,t)/F(1,0)$ with $F(1,t)/F(1,0)=1-t^2$~\cite{Jafferis:2011zi,Freedman:2013oja}. The mass deformation takes us beyond minimal gauged supergravity. With both the squashing and the mass, this relation is modified; see \eqref{4dsugraresult} below.

In the formulas of~\cite{Hosseini:2019iad,Hristov:2021qsw}, the two-derivative free energy of the 3d holographic theory is given by the prepotential $\mathcal{F}\propto\sqrt{X^0X^1X^2X^3}$ of the $U(1)^4$ gauged supergravity~\cite{Cvetic:1999xp} that contains all the solutions above, as shown on the round sphere in~\cite{Zan:2021ftf}. Higher-derivative interactions let the prepotential depend also on the squared Weyl multiplet $A_W$ (each contributes two derivatives),\footnote{The prepotential depends in addition on the so-called kinetic multiplet $A_T$ (each contributes two derivatives), which is used to construct the Gauss--Bonnet invariant. However its powers do not change the dependence on $b$.} and a term of degree $m$ in $A_W$ has derivative order $2m+2$, after taking into account the chiral superspace integral, and contributes a term proportional to $Q^2[(b-b^{-1})/Q]^{2m}$ with $Q=b+b^{-1}$ in the free energy~\cite{Hristov:2022plc}.

By general arguments, one expects that only F-terms contribute to such supersymmetric observables~\cite{Bobev:2020egg,Bobev:2021oku,Binder:2021euo,Hristov:2021qsw,Zan:2021ftf}, which can appear up to degree three in $A_W$ coming from an eight-derivative correction in 10d.
However, for the ABJM theory, the general result of~\cite{Bobev:2025ltz} shows that the $\zeta(3)$ term in its free energy is linear in $Q^2$ at arbitrary masses, so that only terms of degree zero and one contribute. This also follows from the one-loop determinant proposed in~\cite{BenettiGenolini:2026kjy}. For a single mass it reads, with $t=-2im/Q$,
\begin{equation}\label{4dsugraresult}
 \frac{\Delta F(b,t)}{\Delta F(1,0)}=\frac{Q^2}{4}\,(1+t^2)-\frac{(b-b^{-1})^2}{2}\,(1-t^2)\,,
\end{equation}
where the first term is of degree zero and the second of degree one in $A_W$. It reduces to \eqref{eq:abjm-opposite} at $t=0$ and to \eqref{ABJMmassdeformation} at $b=1$. Our direct bulk calculation in 10d checks \eqref{4dsugraresult} for these cases as explained above.

\subsection{Type IIB example: Leading $\alpha'$ correction to $\mathcal{N}=2^{*}$ super Yang--Mills on ${\rm S}^{4}$}
\label{sec:N2star}

In this section, we consider $\mathcal{N}=2^{*}$ super Yang--Mills (SYM) theory on a four-sphere of radius $a$, which corresponds to $\mathcal{N}=4$ SYM deformed by a mass $m$ for the adjoint hypermultiplet~\cite{Pestun:2007rz,Bobev:2013cja}.
In $\mathcal{N}=2$ language, the hypermultiplet contains the complex scalars $Z_{1,2}$ and the fermions $\chi_{1,2}$.
The terms of the mass deformation that are quadratic in the fields are~\cite{Bobev:2013cja}
\begin{equation}
    \mathcal{L}_{m}^{(2)}
    =
    m^{2}\operatorname{tr}\!\left(|Z_{1}|^{2}+|Z_{2}|^{2}\right)
    +\frac{m}{2}\operatorname{tr}\!\left(\chi_{1}\chi_{1}+\chi_{2}\chi_{2}
    +\mathrm{h.c.}\right)
    +\frac{im}{2a}\operatorname{tr}\!\left(Z_{1}^{2}+Z_{2}^{2}
    +\mathrm{h.c.}\right)\,,
    \label{eq:N2star-mass-deformation}
\end{equation}
where the last term is required by supersymmetry on the four-sphere.
The deformation also contains cubic scalar couplings, linear in $m$, fixed by supersymmetry~\cite{Pestun:2007rz,Bobev:2013cja}.

We compare the field theory with its supergravity dual through the partition function $Z$ of the $SU(N)$ theory on the four-sphere.
In the planar limit at large 't Hooft coupling $\lambda=g_{\rm YM}^{2}N$, the leading $\alpha'$ correction determines the term of $\log Z$ that is proportional to $\zeta(3)$ and of order $\lambda^{-3/2}$.
We focus on the part of this term of order $m^{6}$ and write it as
\begin{equation}
    \frac{\partial^{6}\log Z}{\partial(ma)^{6}}\bigg|_{m=0}
    =
    \ldots+X_{6}\,\frac{\zeta(3)N^{2}}{\lambda^{3/2}}+\ldots\,,
    \label{eq:N2star-X6}
\end{equation}
where the dots stand for terms with a different dependence on $\lambda$.
We choose this order because the terms of lower order are already determined by the ${\cal R}^{4}$ curvature coupling of the correction.\footnote{Indeed, the term of order $m^{4}$ is related by supersymmetry to an integrated four-point function of the stress-tensor multiplet \cite{Binder:2019jwn,Chester:2020dja}.
Moreover, on the gravity side these two orders receive contributions from finite boundary counterterms~\cite{Bobev:2013cja}, which are not known at this order in $\alpha'$. It would be interesting to use our results here to study the six-point (and higher-point) correlators of the stress-tensor multiplet.}

Supersymmetric localization of the SYM reduces $Z$ to a matrix integral \cite{Pestun:2007rz}, whose saddle-point equation at strong coupling has been studied in \cite{Russo:2012ay,Buchel:2013id,Russo:2013qaa,Chen-Lin:2014dvz}.
At order $m^{6}$, a high-precision numerical solution of this equation, fitted at large $\lambda$, gives 
\begin{equation}
    X_{6}=-2160\,.
    \label{eq:N2star-X6-localization}
\end{equation}
Appendix~\ref{app:N2star-localization} describes the numerical computation that gives this value, as well as the full nonlinear $(ma)$ dependence at the order $\lambda^{-3/2}$ in the large $N$ free energy (see \eqref{eq:N2star-closed-form}). 
Our goal is to reproduce it from the ten-dimensional effective action.

\paragraph{The ten-dimensional background}
At strong coupling, the holographic dual is described by a supersymmetric solution of type IIB supergravity whose boundary conditions are set by the sources in \eqref{eq:N2star-mass-deformation}.
It was found in five-dimensional gauged supergravity~\cite{Bobev:2013cja} and then uplifted to ten dimensions~\cite{Bobev:2018hbq,Gautason:2026dcl}, and it depends on the mass only through the product $ma$~\cite{Bobev:2013cja}.
In units of the asymptotic AdS radius $L$, the Einstein-frame metric is~\cite{Gibson:2026mqk,Gautason:2026dcl}
\begin{equation}\label{eq:N2star-metric}
\begin{split}
 ds^2=(Q_1Q_2)^{1/4}\sqrt{1+m^2a^2}\,\bigg\{&\frac{1}{\sinh^2u}
 \left[\frac{du^2}{1+m^2a^2\rho^2}+d\Omega_4^2\right]
 +\frac{d\theta^2}{\Delta}+\frac{\sin^2\theta\,d\varphi^2}{Q_2}\\
 &+\cos^2\theta\left[\frac{\Delta\,(e_+^2+e_-^2)}{(1+m^2a^2)\,Q_1}
 +\frac{(1+m^2a^2\rho^2)\,\sigma_3^2}{\Delta\,Q_2}\right]\bigg\}\,,
\end{split}
\end{equation}
where $d\Omega_4^2$ is the metric of the unit four-sphere.
The functions in the metric are
\begin{equation}\label{eq:N2star-solution}
\begin{split}
 \rho&=\sinh^2u\,\log\coth\frac u2-\cosh u\,,\qquad
 \Delta=1-m^2a^2\rho\cosh u-i\,ma\,(1+\rho\cosh u)\cos\omega\,,\\
 Q_1&=\Delta\cos^2\theta+(1+m^2a^2\rho^2\cosh^2u)\sin^2\theta\,,\qquad
 Q_2=\Delta\cos^2\theta+(1+m^2a^2\rho^2)\sin^2\theta\,,
\end{split}
\end{equation}
and the one-forms and the function $f$ are
\begin{equation}\label{eq:N2star-forms}
\begin{split}
 \sigma_3&=-\tfrac12(d\xi_-+\cos\omega\,d\xi_+)\,,\qquad
 e_+=-\tfrac12 d\omega-f\tan\theta\,d\theta\,,\\
 e_-&=\tfrac12\sin\omega\,d\xi_+-f\sigma_3\,,\qquad
 f=\frac{i\,ma\,(1+\rho\cosh u)\sin\omega}{\Delta}\,.
\end{split}
\end{equation}

The coordinate $u$ is the radial coordinate of the asymptotically AdS space, with the conformal boundary at $u=0$, and the four-sphere shrinks smoothly to a point as $u\to\infty$.
At zero mass, $u$ is related to the geodesic distance $s$ from the center by
\begin{equation}\label{eq:N2star-radius}
 \sinh u\,\sinh s=1\,,
\end{equation}
so $u$ decreases exponentially with $s$ near the boundary.
The other coordinates are the five angles of the internal space, with the ranges
\begin{equation}
 0\leq\theta\leq\frac{\pi}{2}\,,\quad 0\leq\omega\leq\pi\,,\quad
 0\leq\varphi<2\pi\,,\quad 0\leq\xi_+<2\pi\,,\quad 0\leq\xi_-<4\pi\,.
\end{equation}
At nonzero mass, these angles parametrize a deformed five-sphere, which becomes round at the boundary.

The mass also turns on the axion, the dilaton, and the two-form potentials~\cite{Bobev:2018hbq}, which, unlike the metric, depend on $\varphi$.
In the conventions of \eqref{eq:PGdef} with $g_s=1$, the axion and the dilaton are
\begin{equation}\label{eq:N2star-axion}
 e^\phi=\frac{Q_1\sin^2\varphi+Q_2\cos^2\varphi}{\sqrt{Q_1Q_2}}\,,\qquad
 C_0=\frac{m^2a^2\rho^2\sinh^2u\sin^2\theta\sin 2\varphi}
 {2(Q_1\sin^2\varphi+Q_2\cos^2\varphi)}\,.
\end{equation}
The two-form potentials are
\begin{equation}\label{eq:N2star-twoforms}
\begin{split}
 B&=-\cos\varphi\,\Psi_2+\sin\varphi\,d\varphi\wedge\Psi_1\,,\qquad
 C_2=\sin\varphi\,\Psi_2+\cos\varphi\,d\varphi\wedge\Psi_1\,,\\
 \Psi_2&=\frac{ma\,\rho\sinh u\cos\theta}{2\sqrt{1+m^2a^2}}
 \left[\frac{2(1+m^2a^2)}{\Delta}\,d\theta\wedge\sigma_3
 +\frac{\Delta}{Q_1}\sin 2\theta\,e_+\wedge e_-\right]\,,\\
 \Psi_1&=\frac{\sqrt{1+m^2a^2}\,ma\,\rho\sinh u\cos\theta\sin 2\theta}{2Q_2}\,\sigma_3\,,
\end{split}
\end{equation}
where $\Psi_1$ and $\Psi_2$ are independent of $\varphi$.
The internal part of the four-form potential then determines the five-form,
\begin{equation}\label{eq:N2star-fiveform}
\begin{split}
 C_4&=-\frac{\Delta(Q_1+Q_2)}{2Q_1Q_2}\cos^4\theta\,
 e_+\wedge e_-\wedge\sigma_3\wedge d\varphi\,,\\
 F_5&=(1+i\star)\left[dC_4-\tfrac12 C_2\wedge H+\tfrac12 B\wedge F_3\right]\,,
\end{split}
\end{equation}
where the factor of $i$ implements the self-duality of \eqref{eq:PGdef} in Euclidean signature.
The Hodge star refers to the orientation $(u,{\rm S}^4,\theta,\varphi,\omega,\xi_+,\xi_-)$.

\paragraph{Evaluating the action}
We now obtain $X_{6}$ from the leading $\alpha'$ correction $\Delta S_{\rm IIB}$ to the Euclidean action, namely the eight-derivative term of \eqref{eq:Sstring} with the Lagrangian $L^{{\cal R}^4}_{\rm IIB}$ of \eqref{eq:R4sum}.
At first order in the correction, the change of $\log Z$ is minus $\Delta S_{\rm IIB}$ evaluated on the solution of the two-derivative theory, up to boundary terms.
We therefore expand $\Delta S_{\rm IIB}$ in $m$ and define a number $\widetilde K_{6}$ through the coefficient of $(ma)^{6}$,
\begin{equation}
    \Delta S_{\rm IIB}\Big|_{(ma)^{6}}
    =
    \frac{\zeta(3)N^{2}}{18432\,\pi\,\lambda^{3/2}}\,\widetilde K_{6}\,,
    \label{eq:N2star-K6-def}
\end{equation}
where the numerical factor is a convention.

Boundary terms can contribute to the on-shell action in general, but not to the coefficient of $(ma)^{6}$, as we explain in Appendix~\ref{app:N2star-boundary}.
Finite local counterterms on ${\rm S}^4$ evaluate to polynomials of degree at most two in $m^2a^2$, so that boundary contributions at higher orders in $m$ could arise only from a logarithmic divergence, through the dependence of the cutoff on the mass.
At order $\lambda^{-3/2}$ there is no new logarithmic divergence: the coefficients of these divergences are fixed by the conformal anomaly and by the two-point functions of the operators in \eqref{eq:N2star-mass-deformation} (belonging to the stress-tensor multiplet), which do not depend on $\lambda$~\cite{Lee:1998bxa}.
Moreover, the sources in \eqref{eq:N2star-mass-deformation} form a background vector multiplet for the flavor symmetry, so that supersymmetry fixes them in terms of $m$ and the flavor charge fixes the normalization of $m$.
The $\alpha'$ correction could also change the boundary conditions that correspond to these sources.
 Such a change would contribute to $\log Z$ at the same order as $\Delta S_{\rm IIB}$, through the one-point functions of the two-derivative theory, which are not polynomial in $m$.
However, the boundary conditions are imposed at the cutoff, so that the change is local in the sources and the curvature.
It would then correct the anomaly in the same way as the boundary terms, and is therefore absent.
Comparing \eqref{eq:N2star-K6-def} with \eqref{eq:N2star-X6} then gives
\begin{equation}
    X_{6}=-\frac{5}{128\,\pi}\,\widetilde K_{6}\,.
    \label{eq:N2star-X6-K6}
\end{equation}

To compute $\widetilde K_6$, we contract the curvature and the field strengths of the uplift as in the explicit action \eqref{eq:R4sum}.
In the following, we first integrate over the angle $\varphi$, which projects the Lagrangian onto its $U(1)$ R-symmetry charges (see below \eqref{eq:PGdef}). Then we show that, at fixed order in $m$, the integrand is a polynomial in the two remaining angular variables and in the function $\rho$ of \eqref{eq:N2star-solution}, so that the angular integrals reduce to finite sums. Eventually, the radial integral is elementary and produces the final result \eqref{eq:N2star-K6-result}.
We note that for real mass the metric is complex, but since we need only the expansion in $m$, we can continue $m$ to imaginary values with $|ma|<1$ (in the domain of analyticity for the background).
The metric, the axion, and the dilaton are then real, whereas the two-forms are imaginary.
As a result, $\bar G$ is not the complex conjugate of $G$, and we must continue $\bar P$ and $\bar G$ independently of $P$ and $G$.

\paragraph{Integrating over the angle $\varphi$}
A shift of $\varphi$ leaves the Einstein-frame metric and $F_5$ invariant and, by \eqref{eq:N2star-axion} and \eqref{eq:N2star-twoforms}, acts on the axio-dilaton and the two-forms by the $U(1)$ R-symmetry subgroup of $SL(2,\mathbb R)$.
Under this rotation, a monomial changes only by a phase set by its $U(1)$ R-symmetry charge $q$, because all derivatives are $U(1)$ covariant.
The charge $q$ sector $L_q$ of the Lagrangian $L^{{\cal R}^4}_{\rm IIB}$ in \eqref{eq:R4sum}, namely the sum of its monomials of charge $q$, therefore satisfies
\begin{equation}\label{eq:N2star-phase}
 L_q\big|_{\varphi}=e^{-iq\psi}\,L_q\big|_{\varphi=0}\,,\qquad
 \tan\psi=\kappa\tan\varphi\,,\qquad \kappa=\sqrt{Q_1/Q_2}\,,\qquad
 \frac{d\psi}{d\varphi}=e^{-\phi}\,,
\end{equation}
where $i\kappa$ is the axio-dilaton at $\varphi=0$ and $\psi$ increases continuously with $\varphi$.
The angle $\psi$ is the phase of the $U(1)$ rotation that accompanies the shift of $\varphi$. It coincides with $\varphi$ when $Q_1=Q_2$, in particular at zero mass, where the shift of $\varphi$ is an isometry of the round five-sphere.
Changing variables from $\varphi$ to $\psi$ and combining the phase with the dilaton factor $e^{-3\phi/2}$ in \eqref{eq:Sstring}, the integral over $\varphi$ gives the following weight for the $U(1)$ charge $q$ sector of the full action $\Delta S_{\rm IIB}$,
\begin{equation}\label{eq:N2star-weight}
 W_q=\int_0^{2\pi}d\psi\,
 \left(\frac{\kappa^2\cos^2\psi+\sin^2\psi}{\kappa}\right)^{1/2}
 \cos(q\psi)\,,
\end{equation}
where only the real part of the phase survives, by the reflection of $\psi$.
The weight depends on the mass through $\kappa^2-1$, which is proportional to
\begin{equation}\label{eq:N2star-Qdiff}
 Q_1-Q_2=m^2a^2\rho^2\sinh^2u\,\sin^2\theta\,.
\end{equation}
Expanding the square root in this quantity, we find that $W_q$ vanishes for odd $q$ and starts at order $m^{|q|}$ for even $q$.
The charges that occur in \eqref{eq:R4sum} are all even (see below \eqref{eq:linear} and Table~\ref{tab:numterms}), and the fields in a monomial of charge $q$ supply at least $|q|$ further powers of $m$, since $G$ starts at order $m$ and $P$ at order $m^2$ by \eqref{eq:N2star-twoforms} and \eqref{eq:N2star-axion}.
Thus only the charge sectors with $q=0,\pm2$ contribute to $\widetilde K_6$.

\paragraph{Reducing the remaining angular integrals}
Since the Lagrangian does not depend on the position on the four-sphere or on the angles $\xi_\pm$, the integrals over these coordinates give only constants.
For the angles $\theta$ and $\omega$, we change variables to
\begin{equation}\label{eq:N2star-munu}
 \mu=\cos^2\theta\,,\qquad \nu=\cos\omega\,.
\end{equation}
The correction $\Delta S_{\rm IIB}$ then reduces to the integral of a radial density $j(u)$, whose coefficient of $(ma)^n$ we denote by $j_n(u)$.
In terms of the weights, we obtain
\begin{equation}\label{eq:N2star-density}
\begin{split}
 \widetilde K_6&=\int_0^\infty du\,j_6(u)\,,\qquad
 j(u)=\sum_{n\geq0}(ma)^n j_n(u)\,,\\
 j(u)&=-\frac{(1+m^2a^2)^{3/2}}{2\sinh^5u}
 \int_0^1\mu\,d\mu\int_{-1}^1d\nu\,(Q_1Q_2)^{1/4}\sum_q W_q L_q\,,
\end{split}
\end{equation}
where the charge $q$ sector interaction $L_q$ is evaluated at $\varphi=0$ after taking the derivatives, and the prefactor follows from the normalization of $\widetilde K_6$ in \eqref{eq:N2star-K6-def}.

At fixed order in $m$, the integrals over $\mu$ and $\nu$ in \eqref{eq:N2star-density} reduce to finite sums.
Indeed, each power of $m$ introduces harmonics on ${\rm S}^5$ of degree at most two, as in 
\ie 
Q_i=1-i\,ma\,(1+\rho\cosh u)\,\mu\nu+O(m^2a^2)\,,
\fe
and covariant derivatives on the round sphere preserve the degree.
Since $\mu$ and $\mu\nu$ are quadratic in the embedding coordinates, the coefficient of $m^n$ in the integrand is a polynomial of degree at most $n$ in each of $\mu$ and $\nu$, with one more power of $\mu$ from the measure.
At sixth order, the integrand is thus a polynomial in $\mu$ and $\nu$, which we integrate exactly, and it remains to determine the dependence of the density $j_6(u)$ on $u$.

\paragraph{Reducing the radial integral}
The radial dependence at fixed order in $m$ is equally constrained.
The solution is elementary in $u$ except for the function $\rho$ of \eqref{eq:N2star-solution}, which contains a logarithm, and $\rho$ enters only polynomially.
Indeed, as in \eqref{eq:N2star-Qdiff}, each factor of $\rho$ in the uplift comes with at least one power of $m$, and radial derivatives do not raise the degree in $\rho$, because
\begin{equation}\label{eq:N2star-rhoprime}
 \frac{d\rho}{du}=\frac{2(\rho\cosh u+1)}{\sinh u}\,.
\end{equation}
After the angular integrals, the radial density $j_6(u)$ of \eqref{eq:N2star-density} therefore takes the form
\begin{equation}\label{eq:N2star-radial}
j_6(u)=\sum_{k=0}^6 A_{k}(u)\,\rho(u)^k\,,
\end{equation}
where $A_k(u)$ is $\pi/\sinh^3u$ times a polynomial in $\cosh u$ of degree at most $k+6$ which we determine in Appendix~\ref{app:N2star-radial}.

\paragraph{Final result}
In Appendix~\ref{app:N2star-radial} we find a polynomial $Q$ in two variables such that the radial density \eqref{eq:N2star-radial} is a total derivative,
\begin{equation}\label{eq:N2star-antiderivative}
 j_6(u)=\pi\,\frac{d}{du}\,\frac{Q(\cosh u,\rho(u))}{\sinh^2u}\,.
\end{equation}
This function vanishes in the interior at $u\to\infty$, where the four-sphere shrinks, and its value at the boundary $u\to0$ gives
\begin{equation}
    \widetilde K_{6}=55296\pi\,,
    \label{eq:N2star-K6-result}
\end{equation}
in agreement with the localization value \eqref{eq:N2star-X6-localization} by \eqref{eq:N2star-X6-K6}.

We emphasize that this agreement tests the eight-derivative action $\Delta S_{\rm IIB}$ well beyond the ${\cal R}^4$ term.
 The orders $m^2$ and $m^4$ in the SYM free energy are determined by the four-point couplings, as explained below \eqref{eq:N2star-X6}, so that $m^6$ is the first order that probes the interactions beyond four points on the AdS vacuum. Indeed, since the curvature and the five-form do not vanish at zero mass, monomials of \eqref{eq:R4sum} with any number of fields from four to eight contribute to $\widetilde K_6$.
Their contributions cancel almost completely: in the form of the action that we evaluate, the monomials with seven and eight fields each contribute about $10^{16}$ in magnitude, with opposite signs, whereas the total is of order $10^{5}$.
The integer $X_6=-2160$ therefore depends on the relative coefficients of the couplings with five to eight fields, which we determined in Section~\ref{sec:iib} from string amplitudes with up to eight external states through \eqref{eq:linear}.
We have also checked the orders $m^8$ and $m^{10}$ in the same way: the bulk integrals are again elementary, and they give $X_8=100800$ and $X_{10}=-7938000$, defined in a similar way as in \eqref{eq:N2star-X6}, in agreement with the closed form \eqref{eq:N2star-closed-form} from localization.

\section{Discussion}
\label{sec:discussion}

In this paper, we computed the leading stringy correction to the bosonic sectors of the type II supergravity actions explicitly in terms of the low-energy fields. This correction is the tree-level completion of the ${\cal R}^4$ term~\cite{Gross:1986iv,Grisaru:1986vi}. For type IIA, we used the duality with M-theory~\cite{Witten:1995ex,Townsend:1995kk} to extract the correction from the one-loop winding contribution in eleven-dimensional supergravity~\cite{Green:1997as,Herderschee:2026ygp}. For type IIB, we used supersymmetry~\cite{Boels:2012zr,Wang:2015jna,Wang:2015aua,Green:2019rhz} and tree-level string amplitudes with up to eight external states. We constructed these amplitudes by double copying open-string amplitudes~\cite{Kawai:1985xq}, using recent results for their $\alpha'$ expansion~\cite{Mafra:2011nv,Mafra:2011nw,Schlotterer:2012ny,Broedel:2013aza,Stieberger:2013wea,Stieberger:2014hba,Schlotterer:2018zce}. We also derived the type IIB action a second time from the type IIA action using T-duality~\cite{Buscher:1987sk,Buscher:1987qj,Bergshoeff:1995as,Hassan:1999bv}: the T-duality equations alone fix every coefficient, and the result coincides with the one obtained from string amplitudes. Since the two derivations are independent, this agreement also tests the duality between type IIA string theory and M-theory beyond the two-derivative level. Finally, we used these explicit actions to compute the leading stringy corrections to two partition functions. The first is that of ABJM theory on a squashed sphere~\cite{Martelli:2011fu}, and our result agrees with supersymmetric localization~\cite{Kapustin:2009kz,Nosaka:2015iiw,Chester:2021gdw,Bobev:2025ltz}. The second is that of $\mathcal{N}=2^{*}$ super Yang--Mills theory on the four-sphere~\cite{Bobev:2013cja,Bobev:2018hbq}. For this theory, we computed the term of sixth order in the mass in closed form. It is the first order that probes the interactions beyond four points on the AdS vacuum, and it agrees with localization~\cite{Pestun:2007rz}. We also treated ABJM theory on the branched sphere and with a mass deformation.

The explicit actions can be evaluated on any solution of type II supergravity. {In Appendix~\ref{app:thermal-bmn} we compute the leading stringy correction to the thermal free energy of the BMN matrix model~\cite{Berenstein:2002jq} through order $\mu^2$. It would be interesting to extend this calculation to arbitrary $\mu/T$ on the same black hole branch.} They could also be used for correlation functions \cite{Biggs:2023sqw,Biggs:2025qfh,Bobev:2025idz} in the BFSS model~\cite{Banks:1996vh,Itzhaki:1998dd,Hanada:2011fq}. More generally, Monte Carlo~\cite{Berkowitz:2016jlq,Pateloudis:2022ijr} and quantum simulations~\cite{Gharibyan:2020bab,Rinaldi:2021jbg,Maldacena:2023acv,Halimeh:2024bth} are often more tractable away from the strict strong-coupling limit, where stringy corrections to the supergravity approximation can become important. Explicit computations of these corrections therefore extend the regime in which gravitational predictions can be compared quantitatively with simulations.
Another application is to compute the correction to the partition function of the polarized IKKT model~\cite{Hartnoll:2024csr,Komatsu:2024bop,Komatsu:2024ydh}.

An important ingredient we do not fully address here concerns the boundary terms that accompany the bulk actions, which are essential for holographic applications. Already in the two-derivative theory, finite boundary terms required by supersymmetry contribute to the on-shell action and play a crucial role in producing consistent field theory observables~\cite{Freedman:2013oja,Bobev:2013cja}. 
An open question is the form of the supersymmetric boundary terms that would accompany the higher-derivative interactions in the bulk, which we did not determine here.  As a result, our $\mathcal{N}=2^{*}$ SYM comparison between field theory and type IIB in the bulk does not address the terms of second and fourth order in the mass. Deriving the boundary terms from first principles at this order would remove this restriction.

\section*{Acknowledgements} We thank Manki Kim, Igor Klebanov, Silviu Pufu, Juan Maldacena, Ruben Minasian, Chintan Patel, and Xi Yin for helpful discussions. 
The computations in this work were performed on the Torch cluster of NYU High Performance Computing, the Typhon cluster at the Institute for Advanced Study, and the Della cluster of Princeton Research Computing at Princeton University. We thank their staff for their support.
The work of A.H. was supported by the U.S. Department of Energy, Office of Science, Office of High Energy Physics under grant Contract Number DE-SC0012567 (High Energy Theory research) and by DOE grant contract number DE-SC0025937. The work of Y.W. was supported by the NSF Grant 2609962 and by the Ambrose Monell Foundation and the Friends of the Institute for Advanced Study. The work of A.H. was also supported by complimentary access to Google Antigravity and frontier Gemini 4 models (Argon, Carbon and Neon) provided through Google's program to accelerate scientific workflows in Google Antigravity. 

{\bf Note added}: As we were finishing the paper, we became aware that \cite{Hohm:TranscendentalDFT} was studying $\alpha'^{3}$ corrections in the NS-NS sector using different methods.  \newline

\section*{AI statement} 

Carbon (Gemini), Claude Opus and Fable (Anthropic) and Codex (OpenAI) wrote all the code used in this work, and ran and managed the computations on the computing clusters, under the direction of the authors. The authors chose the methods and the checks, and take full responsibility for all contents of this paper. 

The authors also used Argon (Gemini), GPT-6 Astra (OpenAI) and Claude Opus (Anthropic) for formatting, editing and cross-checking. 

\appendix

\section{Gauge fixing and the one-loop operators}\label{app:gauge-fixing}

In this appendix, we derive the eight operators $\Delta_s$ and the weights $w_s$ in the one-loop determinant of Section~\ref{sec:iia-heat-kernel}. To do this, we expand the bosonic action $I_E$ of that section and the gravitino action to second order around a bosonic background $(g_{MN}, A_3)$. We treat the bosonic fields and their ghosts first, and then the gravitino. We denote the gravitino fluctuation by $\psi_M$ and write the bosonic fluctuations as
\begin{equation}
g_{MN}\to g_{MN}+v_{MN}\,,\qquad A_3\to A_3+c\,,\qquad c=\tfrac1{3!}c_{MNP}\,dx^M\wedge dx^N\wedge dx^P .
\end{equation}
We do not assume that the background solves the field equations or that $G_4=dA_3$ is covariantly constant.
We use only the Bianchi identity for $G_4$. When the background does not solve the field equations, the determinant depends on this gauge choice through terms proportional to the field equations that drop out in the on-shell basis of Section~\ref{sec:iia}.

Our conventions for the curvature, the gamma matrices and the contractions of $G_4$ are
\begin{equation}
\begin{gathered}
{}[\nabla_A,\nabla_B]v^M=R^M{}_{NAB}v^N\,,\qquad R_{NB}=R^A{}_{NAB}\,,\qquad \{\gamma^A,\gamma^B\}=2g^{AB}\,,\\
T_{MN}=G_{MABC}G_N{}^{ABC}\,,\qquad G^2=G_{ABCD}G^{ABCD}\,,
\end{gathered}
\end{equation}
and $\gamma^{A_1\cdots A_q}=\gamma^{[A_{1}}\gamma^{A_{2}}...\gamma^{A_{q}]}$ is the antisymmetrized product with unit weight.
On $q$-forms, we use the pairing and the Hodge Laplacian
\begin{equation}
(\alpha,\beta)_q=\frac1{q!}\int d^{11}x\sqrt g\,\alpha_{M_1\cdots M_q}\beta^{M_1\cdots M_q}\,,\qquad \Delta_q=dd^\dagger+d^\dagger d \,,
\end{equation}
where $d^\dagger$ is the adjoint of the exterior derivative $d$.

\paragraph{Gaussian integrals and the weights.}
A field with weight $w_s$ contributes the power $-w_s/2$ of $\det\Delta_s$ to $|Z_{\text{1-loop}}|$. The weights then follow from three Gaussian integrals. A real commuting field with a second-order operator gives the inverse square root of its determinant, so it has weight $1$. A Grassmann ghost--antighost pair gives the determinant itself, so it has weight $-2$. A Majorana fermion with a first-order operator $\mathcal O$ gives a Pfaffian, whose modulus is the square root of $|\det\mathcal O|$. If $\mathcal O$ is anti-Hermitian, this modulus is the fourth root of $\det(-\mathcal O^2)$, so the operator $-\mathcal O^2$ has weight $-\tfrac12$.

\paragraph{Gauge conditions for the metric and the three-form.}
The gauge symmetries of the bosonic fluctuations are diffeomorphisms, generated by a vector $\xi$, and three-form gauge transformations, generated by a two-form $\lambda_2$.
At linear order, they act as
\begin{equation}
\delta v_{MN}=2\nabla_{(M}\xi_{N)}\,,\qquad \delta c=\mathcal L_\xi A_3+d\lambda_2=\iota_\xi G_4+d\lambda_2'\,,\qquad \lambda_2'=\lambda_2+\iota_\xi A_3 \,,
\end{equation}
where we used Cartan's formula for the Lie derivative $\mathcal L_\xi A_3$. We consider de Donder gauge for the metric and Lorenz gauge for the three-form, with the gauge functions
\begin{equation}
\chi_M=\nabla^Nv_{MN}-\tfrac12\nabla_Mv^N{}_N\,,\qquad \chi_2=d^\dagger c \,.
\end{equation}
Instead of setting these functions to zero, we average over them with Gaussian weights. We normalize these weights so that the second-derivative part of the gauge-fixed operator is $-\nabla^2$. This operator acts on $\Phi=(v_{MN},c_{MNP})$ and is defined with respect to the pairing
\begin{equation}\label{eq:app-pairing}
(\Phi,\Psi)=\int d^{11}x\sqrt g\left[\tfrac12v^{MN}\big(w_{MN}-\tfrac12g_{MN}w^P{}_P\big)+\tfrac1{3!}c_{MNP}b^{MNP}\right]\,,\qquad \Psi=(w,b)\,.
\end{equation}
The pairing is negative for the trace $v^M{}_M$, which is the conformal mode. As usual, we rotate the integration contour of this mode so that it contributes as a regular Gaussian, up to an overall phase. The phase from this rotation is not part of the local terms computed in Section~\ref{sec:iia-heat-kernel}.

\paragraph{The bosonic block $B$.}
When $G_4$ is nonzero, its kinetic term mixes the metric and three-form fluctuations. The Chern--Simons term also contributes at second order, but it only couples the three-form fluctuation to itself. In the normalization \eqref{eq:app-pairing}, the gauge-fixed operator on $\Phi$ is
\begin{equation}\label{eq:app-DeltaBraw}
\Delta_B=-\nabla^2+\mathbb A^P\nabla_P+V_B\,,\qquad
\mathbb A^P=\begin{pmatrix}0&\mathcal G^P\\-\mathcal G^{P\dagger}&\mathcal C^P\end{pmatrix}\,,\qquad
V_B=\begin{pmatrix}V_v&0\\-\nabla_P\mathcal G^{P\dagger}&E_3\end{pmatrix},
\end{equation}
where the dagger denotes the transpose with respect to \eqref{eq:app-pairing}, without complex conjugation.
The coefficient $\mathcal G^P$ mixes the two fluctuations,
\begin{equation}\label{eq:app-mixing}
(\mathcal G^Pc)_{MN}=-\tfrac13\delta^P{}_{(M}G_{N)ABC}c^{ABC}+G_{(M}{}^{PBC}c_{N)BC}+\tfrac19g_{MN}G^{PABC}c_{ABC}\,.
\end{equation}
The coefficient $\mathcal C^A$ comes from the Chern--Simons term.
It is defined for every pair of three-forms $b$ and $c$ by
\begin{equation}\label{eq:app-CS}
\tfrac1{3!}b_{MNP}(\mathcal C^Ac)^{MNP}\sqrt g\,d^{11}x=i\,b\wedge G_4\wedge dx^A\wedge c \,.
\end{equation}

The lower-right entry $E_3$ of $V_B$ is the curvature term in the Hodge Laplacian $\Delta_3$ on three-forms,
\begin{equation}\label{eq:app-E3}
\begin{aligned}
\Delta_3&=-\nabla^2+E_3,\\
(E_3c)_{MNP}&=R_M{}^Qc_{QNP}+R_N{}^Qc_{MQP}+R_P{}^Qc_{MNQ}-2R_M{}^Q{}_N{}^Sc_{QSP}-2R_M{}^Q{}_P{}^Sc_{QNS}-2R_N{}^Q{}_P{}^Sc_{MQS}.
\end{aligned}
\end{equation}
The upper-left entry $V_v$ acts on the metric fluctuation as
\begin{equation}\label{eq:app-Vv}
\begin{aligned}
(V_vv)_{MN}={}&-2R_{MPNQ}v^{PQ}-R_M{}^Pv_{PN}-R_N{}^Pv_{MP}+Rv_{MN}+\tfrac29g_{MN}R_{PQ}v^{PQ}+tR_{MN}-\tfrac R9\,t\,g_{MN}\\
&+\tfrac16\big(T_M{}^Pv_{PN}+T_N{}^Pv_{MP}\big)+\tfrac12G_{MPAB}G_{NQ}{}^{AB}v^{PQ}-\tfrac2{27}g_{MN}T_{PQ}v^{PQ}\\
&-\tfrac t{12}T_{MN}+\tfrac{tG^2}{108}g_{MN}-\tfrac{G^2}{48}v_{MN}\,,
\end{aligned}
\end{equation}
where $t=v^M{}_M$ is the trace.

Completing the square puts $\Delta_B$ in the Laplace form
\begin{equation}\label{eq:app-DeltaB}
\Delta_B=-(\mathcal D^B)^2+E_B\,,\qquad \mathcal D^B_P=\nabla_P-\tfrac12\mathbb A_P\,,\qquad E_B=V_B-\tfrac12\nabla_P\mathbb A^P+\tfrac14\mathbb A_P\mathbb A^P \,.
\end{equation}
The matrix $E_B$ is symmetric under the transpose because
\begin{equation}
\mathbb A^{P\dagger}=-\mathbb A^P\,,\qquad V_B-V_B^\dagger=\nabla_P\mathbb A^P ,
\end{equation}
where the second relation uses the Bianchi identity for $G_4$.
The terms with $\nabla_P\mathbb A^P$ and $\nabla_P\mathcal G^{P\dagger}$ vanish when $G_4$ is covariantly constant, but not in general.
The operator $\Delta_B$ acts on the bundle ${\rm Sym}^2V\oplus\Lambda^3V$ of rank 231, where $V$ is the tangent bundle, and has weight $1$.
If we instead used separate determinants for the metric and the three-form, we would lose the loops that contain both fluctuations.

\paragraph{The bosonic ghosts.}
Under gauge transformations with parameters $\xi$ and $\lambda_2'$, the gauge functions vary as
\begin{equation}
\delta\chi_M=\big(\nabla^2\delta_M{}^N+R_M{}^N\big)\xi_N\,,\qquad \delta\chi_2=d^\dagger\iota_\xi G_4+d^\dagger d\lambda_2' \,.
\end{equation}
Since $\delta\chi_M$ does not depend on $\lambda_2'$, the Faddeev--Popov operator is triangular. Its determinant is therefore the product of the determinants of its diagonal entries, and the flux term in $\delta\chi_2$ does not contribute. The first diagonal entry is the operator of the diffeomorphism ghosts,
\begin{equation}
(\Delta_{\rm diff}\xi)_M=-\nabla^2\xi_M-R_M{}^N\xi_N \,.
\end{equation}
It acts on vectors and has weight $-2$ because the ghosts are a Grassmann pair.

The ghosts of the three-form require more care because the gauge symmetry is reducible.
A shift of $\lambda_2$ by $d\lambda_1$ leaves $c$ unchanged, and a shift of $\lambda_1$ by $d\lambda_0$ leaves $d\lambda_1$ unchanged.
We count the resulting ghosts for ghosts with the Hodge decomposition.
Let $K_q$ be the determinant of $\Delta_q$ on co-exact $q$-forms, with zero modes removed.
The exterior derivative maps co-exact $(q-1)$-forms to exact $q$-forms with the same eigenvalues, so $\det\Delta_q$ is the product of $K_q$ and $K_{q-1}$.
We divide the integral over $c$ by the volume of the gauge group and include the Jacobian at each stage of the reducibility.
The result is
\begin{equation}
Z_c=K_3^{-1/2}K_2^{1/2}K_1^{-1/2}K_0^{1/2}=(\det\Delta_3)^{-1/2}(\det\Delta_2)\,(\det\Delta_1)^{-3/2}(\det\Delta_0)^{2}.
\end{equation}
When $G_4$ vanishes, the determinant of $\Delta_3$ is the three-form part of block $B$.
The other factors come from the ghosts and do not depend on $G_4$.
They give the weights $-2$, $3$ and $-4$ for the Hodge Laplacians on two-forms, one-forms and scalars.

The Hodge Laplacians follow from the general formula
\begin{equation}\label{eq:app-Hodge}
(\Delta_q\omega)_{M_1\cdots M_q}=-\nabla^2\omega_{M_1\cdots M_q}+\sum_{r=1}^qR_{M_r}{}^N\omega_{M_1\cdots N\cdots M_q}-2\sum_{r<s}R_{M_r}{}^N{}_{M_s}{}^P\omega_{M_1\cdots N\cdots P\cdots M_q}\,,
\end{equation}
where $N$ and $P$ replace the indices in slots $r$ and $s$.
In particular, the one-form operator $\Delta_1$ differs from $\Delta_{\rm diff}$ by the sign of the Ricci term, so the two operators agree only on a Ricci-flat background.

\paragraph{The gravitino.}
The quadratic gravitino action is
\begin{equation}\label{eq:app-RS}
S_\psi=\tfrac i2\int d^{11}x\sqrt g\,\bar\psi^M\big(\gamma_M{}^{NP}\nabla_N\psi_P+U_M{}^N\psi_N\big)\,,\qquad
U^{MN}=\tfrac1{96}G_{ABCD}\gamma^{MNABCD}+\tfrac18G^{MN}{}_{AB}\gamma^{AB}\,,
\end{equation}
where $\bar\psi_M$ is the Majorana conjugate of $\psi_M$, and $U$ is the coupling of the gravitino to the flux.

Local supersymmetry acts on the gravitino as
\begin{equation}
\delta\psi_M=\nabla_M\epsilon+\tfrac1{288}\big(\gamma_M\gamma^{ABCD}-12\,\delta_M{}^A\gamma^{BCD}\big)G_{ABCD}\,\epsilon \,.
\end{equation}
We fix this symmetry using the gamma trace $F$ as the gauge function, where
\begin{equation}
F=\gamma^M\psi_M\,,\qquad \delta F=(D+W_Q)\epsilon\,,\qquad D=\gamma^M\nabla_M\,,\qquad W_Q=-\tfrac1{288}G_{ABCD}\gamma^{ABCD}\,.
\end{equation}
The coefficient of $W_Q$ is $(11-12)/288$, where the 11 comes from $\gamma^M\gamma_M$.
Since both $F$ and $\epsilon$ are anticommuting, the Faddeev--Popov factor is the inverse determinant of $D+W_Q$, and the ghosts are commuting spinors.
We average over $F$ with a Gaussian that contains the Dirac operator $D$ without flux,
\begin{equation}
S_{\rm gf}=-\tfrac{9i}{8}\int d^{11}x\sqrt g\,\bar\psi^M\gamma_M\,D\,\gamma^N\psi_N \,.
\end{equation}
The normalization of this Gaussian is an inverse Pfaffian of $D$, the Nielsen--Kallosh factor.

We choose the coefficient $9/8$ so that a change of variables turns the gauge-fixed operator into a Dirac operator.
To define this change of variables, we use the map $P$ and its inverse $\Pi$,
\begin{equation}
(P\psi)_M=\psi_M-\tfrac12\gamma_M\gamma^N\psi_N\,,\qquad \Pi_M{}^N=(P^{-1})_M{}^N=\delta_M{}^N-\tfrac19\gamma_M\gamma^N \,.
\end{equation}
The derivative terms of $S_\psi$ and $S_{\rm gf}$ then combine into
\begin{equation}
\gamma_M{}^{NP}\nabla_N\psi_P-\tfrac94\gamma_M D\gamma^N\psi_N=(PDP\psi)_M \,.
\end{equation}
The map $P$ is symmetric under the Majorana pairing and has a constant Jacobian.
In terms of the unconstrained vector-spinor $\psi'=P\psi$, the gauge-fixed action is therefore
\begin{equation}
S_\psi+S_{\rm gf}=\tfrac i2\int d^{11}x\sqrt g\,\bar\psi'^M\big(D\psi'_M+(W_{VS})_M{}^N\psi'_N\big)\,,\qquad W_{VS}=\Pi\,U\,\Pi \,,
\end{equation}
where the products include the vector indices of $\Pi$ and $U$.

The gravitino sector thus contains the first-order operator $D+W_{VS}$ on vector-spinors and the operators $D+W_Q$ and $D$ on spinors.
We express the moduli of their contributions through the squares
\begin{equation}\label{eq:app-fermionops}
\Delta_{VS}=-(D+W_{VS})^2\,,\qquad \Delta_Q=-(D+W_Q)^2\,,\qquad \Delta_D=-D^2 \,.
\end{equation}
The Pfaffian of $D+W_{VS}$ gives the power $\tfrac14$ of $\det\Delta_{VS}$, so its weight is $-\tfrac12$.
The Faddeev--Popov factor gives the power $-\tfrac12$ of $\det\Delta_Q$, so its weight is $1$.
The Nielsen--Kallosh factor gives the power $-\tfrac14$ of $\det\Delta_D$, so its weight is $\tfrac12$.
When $W$ is either $W_{VS}$ or $W_Q$, the square takes the Laplace form
\begin{equation}\label{eq:app-fermionlaplace}
\begin{gathered}
-(D+W)^2=-(\nabla+C^W)^2+E_W\,,\\
C^W_M=\tfrac12\{\gamma_M,W\}\,,\qquad E_W=E_0-W^2+\tfrac12[\nabla_MW,\gamma^M]+C^W_MC^{W,M}\,,
\end{gathered}
\end{equation}
where $E_0$ is the curvature term in the Lichnerowicz formula for $-D^2$.
It equals $R/4$ on spinors, and on vector-spinors it is
\begin{equation}
(E_0\psi)_M=\tfrac14R\psi_M-\tfrac12R_M{}^N{}_{AB}\gamma^{AB}\psi_N \,.
\end{equation}
As in the bosonic block, the term with $\nabla_MW$ does not vanish in general.

We define these moduli by analytic continuation from a case in which the first-order operators are anti-Hermitian.
For an imaginary electric flux, as in the Euclidean ${\rm AdS}_4\times{\rm S}^7$ solution, the operators $D+W$ have this property. The operators in \eqref{eq:app-fermionops} then equal the adjoint squares $(D+W)^\dagger(D+W)$, so they give the moduli exactly. For a general flux, we continue \eqref{eq:app-fermionops} in $G_4$ without taking the complex conjugate of $G_4$. Continuing the adjoint square from real Euclidean flux would instead give a different operator. We do not compute the phases of the fermion Pfaffians and determinants or the contribution of global zero modes.

\paragraph{Checks.}
As a first check, the weighted sum of the ranks $d_s$ vanishes,
\begin{equation}
\sum_sw_sd_s=231-2\cdot11-2\cdot55+3\cdot11-4\cdot1-\tfrac12\cdot352+32+\tfrac12\cdot32=128-128=0 \,,
\end{equation}
where the two terms count the bosonic and fermionic on-shell states of eleven-dimensional supergravity.

We can also compare with the determinant of~\cite{Herderschee:2026ygp} at vanishing $G_4$ on a Ricci-flat background.
In this case, $\mathbb A^P$, $W_{VS}$ and $W_Q$ vanish, and only the Riemann term remains in $V_v$.
Moreover, $\Delta_{\rm diff}$ agrees with $\Delta_1$, and $\Delta_Q$ agrees with $\Delta_D$.
The determinant therefore reduces to the one used in~\cite{Herderschee:2026ygp}.

\section{Closed-string amplitudes at order $\zeta(3)$}\label{app:strings}

In this appendix, we sketch the computation of the leading $\alpha'$ correction to four-point through eight-point tree-level type II closed-string amplitudes. This correction is of order $\zeta(3)\alpha'^3$. For type IIB, it is the amplitude $\mathcal M_n|_{\alpha'^3}$ on the right-hand side of Eq.~\eqref{eq:linear}, which fixes the coefficients $c^{(n)}_i$. For type IIA, it enters the comparison at the end of Section~\ref{sec:iib-tduality}. We obtain the correction in three steps. First, we write closed-string amplitudes in terms of open-string amplitudes. Second, we write open-string amplitudes in terms of ten-dimensional super Yang--Mills (SYM) amplitudes and disk integrals. Third, we compute the disk integrals at order $\zeta(3)$. As a result, all dependence on the external states sits in SYM tree amplitudes, which are cheap to compute. All $\alpha'$ dependence sits in one matrix of polynomials for each number of points.

A tree-level closed-string amplitude is an integral over the positions of the vertex operators on the sphere. Up to normalization, the Kawai--Lewellen--Tye (KLT) relations rewrite it as a sum of products of two open-string amplitudes~\cite{Kawai:1985xq,Bjerrum-Bohr:2010pnr},
\begin{equation}\label{eq:klt}
\mathcal M^{\alpha'}_n=\sum_{\sigma,\rho}\tilde A^{\alpha'}(1,\sigma,n,n-1)\,S^{\alpha'}[\sigma|\rho]\,A^{\alpha'}(1,\rho,n-1,n),
\end{equation}
where the superscript $\alpha'$ marks string amplitudes. The open-string amplitudes are color ordered. In other words, each is the coefficient of a single trace of gauge-group generators, taken in the order of its arguments. The labels $\sigma$ and $\rho$ run over the permutations of the legs $2,\dots,n-2$. The two open-string amplitudes contain the polarizations of the two halves of each closed-string state, and the tilde marks the second half. In particular, NS--NS states such as the graviton are products of two gluons, and Ramond--Ramond states are products of two gluinos. The two gluinos have the same chirality in type IIB and opposite chiralities in type IIA. Since the amplitudes are linear in each polarization, other states, such as the dilaton, follow from sums of such products.

The KLT kernel $S^{\alpha'}$ is a matrix whose entries are products of sine functions~\cite{Kawai:1985xq,Bjerrum-Bohr:2010pnr,Mizera:2016jhj,Mizera:2017cqs}. Each sine function has as its argument $\pi\alpha'$ times a sum of Mandelstam invariants, and it is divided by $\pi\alpha'$. The $\alpha'$ expansion of the kernel therefore contains only even powers of $\pi$. Its leading term is the field-theory kernel $S$, which turns two SYM amplitudes into a supergravity amplitude. The entries of $S$ are polynomials in the Mandelstam invariants.

Open-string tree amplitudes are in turn linear combinations of SYM amplitudes~\cite{Mafra:2011nv,Mafra:2011nw} using the pure spinor formalism~\cite{Berkovits:2000fe},
\begin{equation}\label{eq:Zexp}
A^{\alpha'}(1,\rho,n-1,n)=\sum_\tau Z[\rho|\tau]\,A(1,\tau,n-1,n),\qquad Z=1+\zeta(2)Z^{(2)}+\zeta(3)Z^{(3)}+\dots,
\end{equation}
where $A$ is the color-ordered SYM amplitude and $\tau$ also runs over the permutations of the legs $2,\dots,n-2$. The matrix $Z$ is built from integrals over the positions of the vertex operators on the boundary of the disk, sometimes called Z-theory amplitudes~\cite{Carrasco:2016ldy,Mafra:2016mcc}. These disk integrals contain all the $\alpha'$ dependence, whereas the polarizations enter only through the SYM amplitudes. The entries of $Z^{(2)}$ and $Z^{(3)}$ are polynomials of degrees two and three in $\alpha'$ times the Mandelstam invariants~\cite{Schlotterer:2012ny}. We compute the SYM tree amplitudes numerically, by a recursion in the number of legs~\cite{Berends:1987me,Mafra:2015vca}.

We now substitute Eq.~\eqref{eq:Zexp} into Eq.~\eqref{eq:klt}. Since $\zeta(2)$ is proportional to $\pi^2$, the kernel and the $Z^{(2)}$ terms contribute only even powers of $\pi$. These contributions cancel in the closed-string amplitude, so its first correction is of order $\zeta(3)\alpha'^3$. More generally, Eq.~\eqref{eq:klt} is equivalent to a double copy with the field-theory kernel and one SYM amplitude~\cite{Stieberger:2013wea,Stieberger:2014hba,Schlotterer:2018zce,Brown:2018omk},
\begin{equation}\label{eq:svklt}
\mathcal M^{\alpha'}_n=\sum_{\sigma,\rho}\tilde A(1,\sigma,n,n-1)\,S[\sigma|\rho]\,{\rm sv}\bigl[A^{\alpha'}(1,\rho,n-1,n)\bigr],
\end{equation}
where ${\rm sv}[\,\cdot\,]$ acts on the zeta values in the $\alpha'$ expansion of its argument. This map, known as the single-valued projection, sets every even zeta value, such as $\zeta(2)$ and $\zeta(4)$, to zero. It also doubles every odd zeta value, such as $\zeta(3)$~\cite{Stieberger:2013wea}. Applied to Eq.~\eqref{eq:Zexp}, the projection gives
\begin{equation}\label{eq:svA}
{\rm sv}\bigl[A^{\alpha'}(1,\rho,n-1,n)\bigr]=A(1,\rho,n-1,n)+2\zeta(3)\sum_\tau Z^{(3)}[\rho|\tau]\,A(1,\tau,n-1,n)+\mathcal O(\alpha'^5).
\end{equation}
Substituting Eq.~\eqref{eq:svA} into Eq.~\eqref{eq:svklt} gives the closed-string amplitude at order $\alpha'^3$,
\begin{equation}\label{eq:closedz3}
\mathcal M^{\alpha'}_n\big|_{\alpha'^3}=2\zeta(3)\sum_{\sigma,\rho,\tau}\tilde A(1,\sigma,n,n-1)\,S[\sigma|\rho]\,Z^{(3)}[\rho|\tau]\,A(1,\tau,n-1,n).
\end{equation}
The factor of two reflects the two open-string amplitudes in Eq.~\eqref{eq:klt}. Either of them can contribute the $\zeta(3)$ term, and the two contributions are equal. Equation~\eqref{eq:closedz3} needs only one matrix of disk integrals, which is why we use it instead of Eq.~\eqref{eq:klt}.

The only remaining input is the matrix $Z^{(3)}$. Broedel, Schlotterer, Stieberger and Terasoma showed that the disk integrals at $n$ points follow recursively from those at $n-1$ points~\cite{Broedel:2013aza, Drummond:2013vz}. At order $\zeta(3)$, each step of this recursion is a finite matrix computation, with matrices whose entries are linear in the Mandelstam invariants. We derive these matrices by integration by parts on the disk integrals and use the recursion through six points. At seven and eight points, we use a shortcut. We find that the $\zeta(3)$ term of the open-string gluon amplitudes is the Yang--Mills amplitude with one insertion of the operator
\begin{equation}\label{eq:zeta3op}
\mathcal O_{\zeta(3)}\propto{\rm tr}\bigl(D_eF_{ab}\,D_fF_{ac}\,[F_{ec},F_{bf}]\bigr),
\end{equation}
where $F_{ab}$ is the Yang--Mills field strength and $D_e$ is the gauge-covariant derivative. We fix the normalization of this operator at four and five points, and it then reproduces $Z^{(3)}$ from the recursion at six points. This is expected. By dimensional analysis, the $\zeta(3)$ term of the open-string effective action contains at most five field strengths, so the four- and five-point amplitudes fix it. At seven and eight points, we fit each entry of $Z^{(3)}$ to the gluon amplitudes of this operator. At seven points, the result agrees with the recursion to machine precision. At eight points, it reproduces the operator's gluon amplitudes at kinematic points not used in the fit. Since $Z^{(3)}$ does not depend on the external states, Eq.~\eqref{eq:Zexp} then gives the amplitudes with external gluinos as well.

We evaluate the amplitudes numerically at random complex momenta and polarizations. Two matches fix their normalization relative to the action. The four-point $\zeta(3)$ amplitude fixes the overall coefficient, and the three-point supergravity amplitude fixes the factor that each additional leg contributes. With this normalization, Eq.~\eqref{eq:closedz3} is the amplitude $\mathcal M_n|_{\alpha'^3}$ in Eq.~\eqref{eq:linear}.

We check the amplitudes in several ways. They are gauge invariant and Bose symmetric to numerical precision. Relabelling the legs changes every term in Eq.~\eqref{eq:closedz3} but leaves the amplitudes unchanged. Finally, supersymmetry fixes the type IIB amplitudes whose external states have the maximal total charge under the $U(1)$ symmetry of type IIB supergravity~\cite{Boels:2012zr,Wang:2015aua,Green:2019rhz,Liu:2022bfg}. At six and seven points, our amplitudes agree with these predictions. In the sectors of maximal charge, we therefore use the supersymmetric expression in Eq.~\eqref{eq:linear} instead of the string amplitude, as described in Section~\ref{sec:iib-strings}.

\section{Details of the squashed-sphere ABJM calculation}
\label{app:abjm-squashing}

In this appendix we start by explaining why the $j_4$ and $j_6$ terms integrate to zero, and why  $j_8=0$. It would be interesting to understand whether there is a more elegant supersymmetric formalism that makes these facts more manifest.

\paragraph{The $\tau_A^4$ and $\tau_A^6$ terms.}
To see why $j_4$ and $j_6$ integrate to zero, we choose a basis
of scalar invariants that makes the total derivatives manifest.
We use the notation of Section~\ref{sec:abjm-squashing} and take
covariant derivatives with respect to $g_4$. Let $J$ be the complex structure of the K\"ahler
metric $g_4/(x+y)^2$. From~\eqref{eq:abjm-graviphoton} we obtain
\begin{equation}
 \operatorname{tr} M=2+v^2,\qquad
 (Jv)\cdot M(Jv)=(v^2)^2+v\cdot Mv,\qquad
 \operatorname{tr}(MJMJ)=(v^2)^2-\operatorname{tr}(M^2).
 \label{eq:abjm-hessian-identities}
\end{equation}
At order $\tau_A^6$ at most two derivatives remain after accounting for
the six factors of $F_{\rm gp}$. The first identity thus leaves only
$1$ and $v^2$ in $j_6/f^6$. At order $\tau_A^4$ we have up to four
derivatives. On ${\rm AdS}_4$ we can commute derivatives at the cost of
terms with fewer derivatives. Contractions involving three or four
derivatives of $\log(x+y)$ then reduce to traces. Using
\[
 v\cdot\nabla\operatorname{tr}M=2v\cdot Mv,\qquad
 \nabla^2\operatorname{tr}M=2\operatorname{tr}(M^2)+4v\cdot Mv-6v^2,
\]
we find three additional structures in $j_4/f^4$, namely
$(v^2)^2$, $v\cdot Mv$ and $\operatorname{tr}(M^2)$.

We can trade three of the five structures in $j_4$ and one of the
two in $j_6$ for total divergences. In fact, $\nabla f=-2fv$ and
$\nabla^\mu M_{\mu\nu}=\nabla_\nu\operatorname{tr}M-3v_\nu$ give
\begin{align}
 f^{-n}\nabla\cdot(f^nv)&=2-(2n-1)v^2,\\
 f^{-4}\nabla\cdot(f^4v^2v)&=2v^2-7(v^2)^2+2v\cdot Mv,\\
 f^{-4}\nabla\cdot(f^4Mv)&=\operatorname{tr}(M^2)-3v^2-6v\cdot Mv.
\end{align}
Modulo total divergences, only two basis elements remain for $j_4$,
namely $f^4$ and $f^4(v^2)^2$, and just one for $j_6$, namely $f^6$.
We denote their coefficients by $a_1$, $a_2$ and $a_3$, respectively:
\begin{equation}
\begin{aligned}
 j_4&=\nabla\cdot\!\left[f^4(c_1v+c_2v^2v+c_3Mv)\right]
       +a_1 f^4 +a_2f^4 (v^2)^2 ,\\
 j_6&=c_4\nabla\cdot(f^6v)+a_3f^6.
\end{aligned}
\end{equation}
We evaluate the eight-derivative density and perform the
$\mathbb{CP}^3$ average using~\eqref{eq:abjm-cp3-moments}. We fix
the five coefficients in $j_4$ at five points where the resulting linear
system is invertible, and the two in $j_6$ at two points with distinct
values of $v^2$. The result is
\begin{equation}
\begin{aligned}
 a_1&=a_2=a_3=0,\\
 (c_1,c_2,c_3,c_4)&=
 \left(-\frac{239606403617}{12},-\frac{4325376}{35},
 \frac{16023552}{35},-\frac{106779577577353}{22680}\right).
\end{aligned}
\end{equation}
Thus only the total divergences survive. We checked both expressions
at a second value of $b$. The currents
are smooth in the interior and fall off as $y^{-8}$ and $y^{-12}$ in
an orthonormal frame. Since the area of a surface of constant $y$ grows
as $y^3$, their fluxes vanish as $y^{-5}$ and $y^{-9}$, respectively.
This proves~\eqref{eq:abjm-vanishing-integrals}.

\paragraph{The $\tau_A^8$ term.}
Here the cancellation holds pointwise, even before the
$\mathbb{CP}^3$ average. The eight factors of $F_{\rm gp}$ exhaust the
derivative count, so we can use a constant field with
$\star F_{\rm gp}=-F_{\rm gp}$ on a flat base. The coefficient of
$\tau_A^8$ is a polynomial of degree at most four in $u^2$. It vanishes
at all six distinct values of $u^2$ we tested, five of which suffice to
show that it vanishes identically.

\paragraph{The $\tau_A^2$ term.}
We derive~\eqref{eq:abjm-quadratic-basis} pointwise for any
two-form satisfying $dF_{\rm gp}=0$ and $\star_{g_4}F_{\rm gp}=-F_{\rm gp}$.
On unit ${\rm AdS}_4$ these equations imply
\[
 \nabla^\mu(F_{\rm gp})_{\mu\nu}=0,\qquad
 \nabla^2 F_{\rm gp}=-4F_{\rm gp},\qquad
 \nabla^2=\nabla^\mu\nabla_\mu.
\]
In a scalar quadratic in $F_{\rm gp}$ with $2m$ derivatives, we can
eliminate any unpaired volume tensor using $\star_{g_4}F_{\rm gp}=-F_{\rm gp}$.
Since commutators replace two derivatives by a curvature tensor built from the
metric, we can symmetrize derivatives on each factor up to lower-order terms.
Contractions within a factor then give divergences or Laplacians and reduce
to lower order.

At order $2m$ all contractions thus pair indices on opposite factors,
so each factor carries $m$ derivatives. By antisymmetry, at most one
index of each field strength can contract with a derivative. The Bianchi
identity reduces this case to a direct contraction,
\[
 \nabla_a(F_{\rm gp})_{bc}\,\nabla^b(F_{\rm gp})^{ac}
 =\tfrac12\nabla_a(F_{\rm gp})_{bc}\,\nabla^a(F_{\rm gp})^{bc}.
\]
Pairing the remaining $m-1$ derivatives gives
$|\nabla^m F_{\rm gp}|^2
=\nabla_{a_1}\cdots\nabla_{a_m}(F_{\rm gp})_{bc}\,
\nabla^{a_1}\cdots\nabla^{a_m}(F_{\rm gp})^{bc}$.
Defining $f^2=\tfrac14(F_{\rm gp})_{\mu\nu}(F_{\rm gp})^{\mu\nu}$,
the product rule gives
$(\nabla^2)^m f^2=2^{m-2}|\nabla^m F_{\rm gp}|^2+\cdots$, where we have dropped terms with fewer derivatives. Iterating down to $m=0$ gives
\eqref{eq:abjm-quadratic-basis}, since $2m\leq 6$.

We can thus fix the coefficients on a convenient test field.
In Cartesian coordinates on AdS$_4$ we take
\[
 r^2=\sum_{i=1}^4(x^i)^2<1,\qquad
 g_4=\frac{4\sum_{i=1}^4(dx^i)^2}{(1-r^2)^2},\qquad
 F_{\rm gp}=dx^1\wedge dx^2-dx^3\wedge dx^4.
\]
This test field is closed and satisfies
$\star_{g_4}F_{\rm gp}=\star_{\rm flat}F_{\rm gp}=-F_{\rm gp}$.
We have $f^2=(1-r^2)^4/16$, and the radial Laplacian gives
\[
\begin{aligned}
 \nabla^2 f^2&=(12r^2-8)f^2,\\
 (\nabla^2)^2 f^2&=(240r^4-312r^2+88)f^2,\\
 (\nabla^2)^3 f^2&=(7200r^6-13920r^4+8112r^2-1328)f^2.
\end{aligned}
\]
After division by $f^2$ the four basis elements have distinct degrees
in $r^2$, so one test field suffices. Averaging the density over $\mathbb{CP}^3$ gives
\begin{equation}
 \frac{j_2}{f^2}=2654208\,r^4+\frac{4412560661631}{160}\,r^2
             -\frac{1470936129237}{80}.
\end{equation}
There is no $r^6$ term, so $(\nabla^2)^3 f^2$ drops out. Matching the remaining powers gives
\begin{equation}
 j_2=294912\,f^2+\nabla^2\!\left(
 \frac{294207515793}{128}f^2+\frac{55296}{5}\nabla^2 f^2\right).
\end{equation}

\paragraph{Boundary conditions.}
For the physical solution~\eqref{eq:abjm-graviphoton}, $F_{\rm gp}$
and its covariant derivatives are $O(y^{-2})$ in an orthonormal frame.
The current in the last equation is therefore $O(y^{-4})$ and its flux
is $O(y^{-1})$. Thus only $294912\,f^2$ contributes to the integral of
$j_2$. The same estimate applies to the squashing-dependent part of
local currents built from field strengths and their derivatives, since
the $\mathbb{CP}^3$ average is even in $F_{\rm gp}$. The $j_0$ term
uses the renormalized volume of ${\rm AdS}_4$.

We impose Dirichlet boundary conditions on the graviphoton
$A$, the source for the R-current~\cite{Martelli:2011fu}.
For the electric flux that determines $N$, we work at fixed
charge. As explained in~\cite{Herderschee:2026ygp}, the Legendre
transform then cancels the contribution from the first-order
shift of the conjugate potential.

\section{Details of the $\mathcal{N}=2^{*}$ example}
\label{app:N2star-details}

In this appendix, we give more detail on three parts of Section~\ref{sec:N2star}.
We first describe the numerical fit that gives the localization value \eqref{eq:N2star-X6-localization} as well as the full mass dependence of the large $N$ SYM free energy at the $\lambda^{-3/2}$ order.
We then discuss the boundary terms in the bulk computation. Finally we evaluate the radial integral exactly.

\subsection{Localization computation}
\label{app:N2star-localization}

To obtain the value of $X_6$ in \eqref{eq:N2star-X6-localization}, we evaluate the matrix integral of Ref.~\cite{Pestun:2007rz} numerically and fit the result at large $\lambda$.
The term of order $m^4$ was found in the same way in Ref.~\cite{Chester:2020dja}.
The matrix integral is over the eigenvalues $x_i$ of a scalar field in the vector multiplet, in units of the inverse radius of the sphere.
It is given by
\begin{equation}\label{eq:N2star-matrix-integral}
\begin{split}
 Z&=\int d^{N-1}x\,\exp\!\left(-\frac{8\pi^2N}{\lambda}\sum_{i=1}^N x_i^2\right)
 \frac{1}{H(ma)^{N-1}}\prod_{i<j}\frac{x_{ij}^2\,H(x_{ij})^2}{H(x_{ij}+ma)\,H(x_{ij}-ma)}\,,\\
 H(x)&=\prod_{n=1}^\infty\left(1+\frac{x^2}{n^2}\right)^{n}e^{-x^2/n}\,,
\end{split}
\end{equation}
where $x_{ij}$ is the difference of $x_i$ and $x_j$, and the eigenvalues sum to zero.
We omit a factor independent of $m$ and the contribution of instantons, which is exponentially small in the planar limit.
In this limit, the matrix integral is dominated by a single eigenvalue density, which solves the saddle-point equation given in Refs.~\cite{Buchel:2013id,Chen-Lin:2014dvz}.
At fixed $\lambda$, we expand this equation in powers of $m^2$ and solve it numerically order by order.
From the solution, we compute the sixth derivative of $\log Z$ to more than 30 digits.
We repeat this computation for 36 values of $\lambda$ between $10^2$ and $10^6$.
We then fit the results with $\lambda$ above 2500 to the series
\begin{equation}\label{eq:N2star-fit}
 \frac{1}{N^2}\,\frac{\partial^6\log Z}{\partial(ma)^6}\bigg|_{m=0}=\sum_{j=0}^{J-1}c_j\,\lambda^{-j/2}\,,
\end{equation}
where the coefficients $c_j$ are free parameters and $J$ is the number of terms.
By \eqref{eq:N2star-X6}, the ratio of $c_3$ to $\zeta(3)$ is $X_6$.
We vary $J$ between 10 and 16 and also vary the range of $\lambda$.
In all of these fits, the ratio agrees with the integer $-2160$ to better than one part in $10^9$.
If we also allow a logarithm of $\lambda$ at order $\lambda^{-3/2}$, with a free coefficient, the ratio changes by less than one part in $10^7$.
As a check, the same fit at order $m^4$ gives 96 for the corresponding ratio.
This value agrees with the fit of \cite{Chester:2020dja} and with the later analytic derivation in \cite{Alday:2023pet}.

The values at orders $m^2$, $m^4$ and $m^6$ are the first three coefficients of the expansion of
\begin{equation}\label{eq:N2star-closed-form}
 \log Z=\ldots-\frac{8\,\zeta(3)N^{2}}{\lambda^{3/2}}\,\frac{m^{2}a^{2}}{\sqrt{1+m^{2}a^{2}}}+\ldots\,,
\end{equation}
whose second, fourth and sixth derivatives with respect to $ma$ at zero mass are $X_2=-16$, $X_4=96$ and $X_6=-2160$ times $\zeta(3)N^2/\lambda^{3/2}$.
We find this closed form by solving the saddle-point equation near the ends of the eigenvalue distribution with the Wiener--Hopf method, as in \cite{Chen-Lin:2014dvz}, assuming that the interference between the two ends does not contribute at order $\lambda^{-3/2}$.
With $X_8$ and $X_{10}$ defined in a similar way as in \eqref{eq:N2star-X6}, it gives $X_8=100800$ and $X_{10}=-7938000$.\footnote{As a further consistency check, we also computed the eighth and tenth derivatives of $\log Z$ numerically and fitted them as in \eqref{eq:N2star-fit}, which gives $X_8\simeq100799.96$ and $X_{10}\simeq-7937990$, within two parts in $10^6$ of the values above.}

\subsection{Boundary terms}
\label{app:N2star-boundary}

In this subsection, we explain why boundary contributions do not change $\widetilde K_{6}$ of \eqref{eq:N2star-K6-def}.
The physical point is the following.
Boundary terms are local on the cutoff surface, and by power counting a local term gives a polynomial of degree at most two in $m^2a^2$.
Higher powers of $m$ can arise only through the logarithm of the cutoff, namely through the conformal anomaly.
In the two-derivative theory this is responsible for the full order $m^{6}$ term in the on-shell action, whereas at order $\lambda^{-3/2}$ the anomaly is not corrected.

We use the radial coordinate of \eqref{eq:N2star-metric}, in which the asymptotic boundary is at $u\to0$ and the four-sphere shrinks at $u\to\infty$. We place the cutoff on a surface of fixed $u$ for all values of $m$.
From the closed-form solution, we find that near the boundary the density $j(u)$ of \eqref{eq:N2star-density} has the form
\begin{equation}
    j(u)
    =
    \frac{(1+m^{2}a^{2})^{2}}{u^{5}}
    \sum_{i\geq 1}
    \left(\frac{m^{2}a^{2}u^{2}}{1+m^{2}a^{2}}\right)^{i}\Phi_{i}(u)\,,
    \label{eq:N2star-near-boundary}
\end{equation}
where the functions $\Phi_{i}$ do not depend on $m$ and are power series in $u$ whose coefficients are polynomials in $\log u$.
The sum starts at $i=1$ because the correction vanishes on ${\rm AdS}_5\times {\rm S}^{5}$.
A local boundary term on the cutoff surface, such as a covariant counterterm or the flux of a total derivative, is built from the same fields and has the form of Eq.~(\ref{eq:N2star-near-boundary}) with one power of $u$ fewer in the denominator and with a possible term with $i=0$.
The part of it that remains finite at the boundary (at $u \to 0$) therefore comes only from the terms with $i\leq 2$, which are polynomials of degree at most two in $m^{2}$.
As a result, such terms can change the coefficients of $m^{2}$ and $m^{4}$ but not $\widetilde K_{6}$.

The exception is a divergent counterterm that contains the logarithm of the cutoff explicitly.
Such a counterterm is defined with the Fefferman--Graham coordinate $\varrho$, which near the boundary is related to $u$ by
\begin{equation}
   \log(\mu_R\varrho)=\log u+C+\ldots\,,\quad
    C=\log(a\mu_R)-\frac{1}{2}\log\left(1+m^{2}a^{2}\right)\,,
    \label{eq:N2star-FG}
\end{equation}
where $\mu_R$ is the renormalization scale and the dots stand for terms that vanish at the boundary $u\to 0$.
A logarithmic divergence $A\log(\mu_R\varrho)$, where by locality $A$ is a polynomial of degree at most two in $m^2a^2$, therefore leaves the finite part $AC$, which contains all powers of $m^2$ through $-\frac12A\log(1+m^2a^2)$.
The same holds for the counterterm with an inverse logarithm that is needed for a scalar dual to an operator of dimension two~\cite{Bobev:2013cja}, whose finite part is also linear in $C$.

The dependence on $C$ is fixed by the conformal anomaly.
Let $\mathcal B$ be the contribution of the boundary terms to $-\log Z$.
Since the mass and the radius enter the logarithms only through $C$, and the bulk integral of $j(u)$ depends only on $ma$, we have
\begin{equation}
    \frac{\partial\mathcal B}{\partial C}=a\,\frac{\partial\mathcal B}{\partial a}\bigg|_{ma}\,.
    \label{eq:N2star-radius-derivative}
\end{equation}
The right-hand side is the response of $-\log Z$ to a constant rescaling of the sphere at fixed $ma$, namely the integrated conformal anomaly at the order considered.
In the two-derivative theory, the anomaly is proportional to $N^2(1+m^2a^2)$. This gives the term proportional to $(1+m^2a^2)\log(1+m^2a^2)$ in the free energy, which dominates the 't Hooft limit of the large $N$ SYM~\cite{Russo:2012ay,Bobev:2013cja}, and with it the whole term of order $m^6$.
At order $\lambda^{-3/2}$, in contrast, the anomaly is not corrected: at zero mass it is fixed by the central charge, which does not depend on $\lambda$, and its dependence on the mass is that of the logarithmic divergence of the one-loop determinant in \eqref{eq:N2star-matrix-integral}, $-(N^2-1)\,m^2a^2\sum_n 1/n$ in $\log Z$, which depends neither on the eigenvalues nor on $\lambda$~\cite{Pestun:2007rz}.
Hence $\mathcal B$ does not depend on $C$ and, by the counting above, it is a polynomial of degree at most two in $m^2a^2$, which does not contribute to $\widetilde K_6$.

As a check, the bulk integral shows no sign of a correction to the anomaly: the logarithmic divergences that we find in it are those of two total-derivative terms, the five-dimensional Laplacians of the square of the scalar field dual to the fermion mass operator and of its squared gradient.
The density of order $m^{2}$ fixes the coefficients of these two terms, and they then reproduce the logarithmic divergence at order $m^{4}$ to 25 digits.

The same argument applies to the relation between the mass and the boundary conditions of the supergravity fields, which the correction could change at this order.
Such a change is a local polynomial in the sources and the curvature, and the resulting variation of the two-derivative action is local on the cutoff surface, so that it is part of $\mathcal B$.
For example, a shift of the mass in the boundary conditions that is cubic in $m$ would turn the term of order $m^{4}$ in the two-derivative action into a term of order $m^{6}$, but such a shift is proportional to $m^3a^2$, which is not polynomial in the curvature.
Therefore, $\widetilde K_{6}$ is the radial integral of $j_{6}$, which is integrable at the boundary, without any subtraction.

\subsection{The radial integral}
\label{app:N2star-radial}

In this subsection, we give the density $j_6(u)$ of \eqref{eq:N2star-radial} and compute its integral $\widetilde K_6$ of \eqref{eq:N2star-density}.
We set $x=\cosh u$.
After the angular integrals in \eqref{eq:N2star-density}, the density takes the form
\begin{equation}\label{eq:N2star-P}
 j_6(u)=\frac{\pi\,P(x,\rho(u))}{\sinh^3 u}\,,\qquad
 P(x,r)=\sum_{k=0}^6\sum_{i=0}^{k+6}p_{ik}\,x^i r^k\,,
\end{equation}
so that the coefficient functions in \eqref{eq:N2star-radial} are $A_k(u)=\pi\sum_i p_{ik}\cosh^iu/\sinh^3u$ with rational coefficients $p_{ik}$ which are nonzero only for $i+k$ even.
To determine them, we use that \eqref{eq:N2star-rhoprime} eliminates the radial derivatives, so that $\rho$ can be treated as an independent variable $r$ at fixed $u$, and we evaluate the polynomial at the seventh roots of unity.

The integral of $j_6$ is again a polynomial in $\cosh u$ and $\rho$, up to a power of $\sinh u$:
\begin{equation}\label{eq:N2star-Qint}
 \int_u^\infty du'\,j_6(u')=-\pi\,\frac{Q(x,\rho(u))}{x^2-1}\,,\qquad
 Q(x,r)=\sum_{k=0}^6\sum_{i=0}^{k+5}q_{ik}\,x^i r^k\,.
\end{equation}
Indeed, by \eqref{eq:N2star-rhoprime}, the derivative of \eqref{eq:N2star-Qint} with respect to $u$ is \eqref{eq:N2star-P} if
\begin{equation}\label{eq:N2star-Q}
 (x^2-1)\,\partial_xQ+2(1+xr)\,\partial_rQ-2x\,Q=P\,,
\end{equation}
which is a linear system for the coefficients $q_{ik}$.
It has a solution with $i+k$ odd.
Moreover, the right-hand side of \eqref{eq:N2star-Qint} vanishes in the interior: at large $x$, the function $\rho=(x^2-1)\operatorname{arctanh}(1/x)-x$ is of order $1/x$, and we find that $Q(x,\rho)$ is of order $x^{-3}$.

The integral $\widetilde K_6$ is the value of \eqref{eq:N2star-Qint} at the boundary, where $x=1$ and $\rho=-1$.
There, $Q$ and $\partial_rQ$ vanish, and $\partial_xQ=-110592$.
Since $\rho+1$ is of order $u^2\log u$ and $x-1$ is $u^2/2$ to leading order, we obtain
\begin{equation}\label{eq:N2star-endpoints}
 \widetilde K_6=\int_0^\infty du\,j_6(u)
 =-\frac{\pi}{2}\,\partial_xQ(1,-1)=55296\pi\,.
\end{equation}
The 37 coefficients $p_{ik}$ and the 33 coefficients $q_{ik}$ are lengthy.
We give them as exact fractions in the ancillary \textsc{Mathematica} file \texttt{j6.m}, which also verifies \eqref{eq:N2star-Q} and the values at the boundary.

\section{The planar stringy correction to thermal BMN}
\label{app:thermal-bmn}

In this appendix, we compute the leading stringy correction to the planar free energy of the BMN matrix model~\cite{Berenstein:2002jq} through second order in the mass $\mu$.
In our normalization, three of the bosonic matrices have mass $\mu/3$ and the other six have mass $\mu/6$.
We work in the type IIA supergravity regime, where $T$ is far above $\mu$ and far below $\lambda^{1/3}$.
We consider the branch of black holes that reduces to the black D0-brane at $\mu=0$~\cite{Costa:2014wya,Santos:2026rrx}. 
In this regime, the planar free energy $F=-T\log Z$ has a double expansion in $T/\lambda^{1/3}$ and $\mu/T$,
\begin{equation}
 \begin{aligned}
 \frac{F}{N^2\lambda^{1/3}}
 &=\left(\frac{T}{\lambda^{1/3}}\right)^{14/5}
 \left[a_0+a_2\left(\frac{\mu}{T}\right)^2+O\!\left((\mu/T)^4\right)\right]\\
 &\quad+\left(\frac{T}{\lambda^{1/3}}\right)^{23/5}
 \left[b_0+b_2\left(\frac{\mu}{T}\right)^2+O\!\left((\mu/T)^4\right)\right]+\cdots .
 \end{aligned}
 \label{eq:thermal-bmn-expansion}
\end{equation}
Classical supergravity determines $a_0$ and $a_2$, while the order-$\alpha'^3$ action determines $b_0$ and $b_2$.
Both $b_0$ and $b_2$ are proportional to $\zeta(3)$.
The value of $b_0$ is known~\cite{Herderschee:2026ygp}, and we find that the leading mass correction is $b_2\simeq-0.001210$.

To find $b_2$, we evaluate the eight-derivative action~\eqref{eq:J8} on the classical black hole through order $\mu^2$.
We do not need the $\alpha'^3$ corrections to the fields because the two-derivative action is stationary on the classical solution at fixed $T$, $\mu$ and D0 charge $N$~\cite{Herderschee:2026ygp}.
At $\mu=0$, the nonzero fields are the metric, the dilaton and the RR field strength $F_2$.
The mass turns on the NS--NS field strength $H_3$ and the RR field strength $F_4$ at order $\mu$, so this gives a change in the stress tensor $O(\mu^2)$. Therefore, the type IIA two-derivative equations of motion (essentially Einstein $+$ matter field equations) give a backreaction on the metric, $\phi$ and $F_2$ at $O(\mu^2)$. After substitution into the eight-derivative correction, we thus get two classes of terms: ones where two fields carry $O(\mu)$ corrections and ones where a single field has an $O(\mu^2)$ correction. We first review the classical solution, then evaluate the correction, and finally consider boundary terms.

\paragraph{The classical solution.}
The black hole was first constructed numerically in~\cite{Costa:2014wya}.
A consistent truncation to two-dimensional $SO(9)$ gauged supergravity later reduced the static field equations to ordinary differential equations in the radial coordinate~\cite{Santos:2026rrx}.
To obtain the type IIA fields, we reduce the solution in Eqs.~(4.1)--(4.8) of~\cite{Santos:2026rrx} on the M-theory circle.
In the conventions of~\eqref{eq:11d_back}, the string-frame metric and the field strengths are
\begin{equation}
 ds^2_{\rm str}=\rho\,h_{ij}dx^i dx^j,\qquad \rho=e^{2\phi/3},\qquad
 F_2=dC_1,\qquad H_3=dB_2,\qquad F_4=dC_3+B_2\wedge F_2 .
\end{equation}
We set $\alpha'=1$ and use a radial coordinate $r$, with the horizon at $r_h$.
The Euclidean time $\tau$ of the matrix model has period $1/T$.
We also define
\begin{equation}
 \hat\tau=(d_0\lambda)^{1/3}\tau,\qquad u=\frac{r}{r_h},\qquad
 f=1-u^{-7},\qquad d_0=240\pi^5 .
\end{equation}
At $\mu=0$, the solution is the black D0-brane,
\begin{equation}
 ds^2_{\rm str}=r^{7/2}f\,d\hat\tau^2+\frac{dr^2}{r^{7/2}f}+r^{-3/2}d\Omega_8^2,\quad
 e^\phi=\frac{(2\pi)^2}{d_0N}\,r^{-21/4},\quad
 C_1=-i\frac{d_0N}{(2\pi)^2}\,(r^7-r_h^7)\,d\hat\tau .
\end{equation}

The mass turns on the potentials $B_2$ and $C_3$ at first order in the dimensionless parameter
\begin{equation}
 \varepsilon=\frac{\mu}{4(d_0\lambda)^{1/3}r_h^{5/2}} .
\end{equation}
To write these potentials, we embed the unit $S^8$ in $\mathbb R^9$ and let $\xi$ be the distance from the origin in the first three directions of $\mathbb R^9$.
At fixed $\xi$, the $S^2$ and $S^5$ factors have radii $\xi$ and $\sqrt{1-\xi^2}$, respectively.
The potentials are
\begin{align}
 B_2&=2\varepsilon r_h^{-3/2}u^{-3}Y\xi^3\,\omega_2,\\
 C_3&=-i\frac{d_0N}{(2\pi)^2}\,\frac23\varepsilon r_h^{11/2}u^5 fY'\xi^3\,d\hat\tau\wedge\omega_2,
\end{align}
where $\omega_2$ is the volume form on the unit $S^2$ and primes denote derivatives with respect to $u$.
The linearized equations for $H_3$ and $F_4$ reduce to a single equation for the function $Y(u)$,
\begin{equation}
 \big[(u^5-u^{-2})Y'\big]'+3u^3Y=0,\qquad
 Y(u)=u^{-1}+c\,u^{-3}+O(u^{-8})\quad (u\to\infty),
 \label{eq:thermal-bmn-profile}
\end{equation}
where the BMN mass fixes the normalization of the leading term.
The solution that is regular at the horizon is
\begin{equation}
 Y(u)=\frac{\Gamma(6/7)\Gamma(3/7)}{u\,\Gamma(2/7)}\,{}_2F_1\!\left(\tfrac17,\tfrac47;1;1-u^{-7}\right),\qquad
 c=-\frac{\Gamma(5/7)\Gamma(3/7)\Gamma(6/7)}{\Gamma(1/7)\Gamma(4/7)\Gamma(9/7)}\simeq-0.3177 .
 \label{eq:thermal-bmn-regular}
\end{equation}

At order $\varepsilon^2$, these fluxes change the metric, the dilaton and $C_1$.
Part of this change is a squashing of the $S^8$ in the $\mathbf{44}$ of $SO(9)$, which we describe by a function $v(u)$ of order $\varepsilon^2$.
Since this squashing is not a singlet, we do not need to solve for $v$ to compute the free energy at this order. (The part of the $O(\varepsilon^2)$ change that is proportional to $v$ gets averaged away when integrated on the sphere.)
In terms of
\begin{equation}
 \Delta=\xi^2 e^{-2v}+(1-\xi^2)e^v,\qquad
 H=1+4\varepsilon^2\xi^2 u^{-3}Y^2,
\end{equation}
the Euclidean metric and the dilaton through order $\varepsilon^2$ are
\begin{align}
 ds^2_{\rm str}
 &=\sqrt{\Delta}\left[r^{7/2} f(1+2\varepsilon^2 a)\,d\hat\tau^2
 +(1+2\varepsilon^2 b)\frac{dr^2}{r^{7/2} f}\right]\\
 &\quad+\frac{r^{-3/2}}{\sqrt{\Delta}}\left[e^v\Delta\frac{d\xi^2}{1-\xi^2}
 +\frac{e^{2v}}{H}\xi^2 d\Omega_2^2+e^{-v}(1-\xi^2)d\Omega_5^2\right],\\
 e^\phi&=\frac{(2\pi)^2}{d_0N}\,r^{-21/4}\Delta^{-3/4}H^{-1/2}.
\end{align}
The radial Einstein equations determine the functions $a(u)$ and $b(u)$ in terms of $Y$,
\begin{equation}
 b=\frac{2YY'}{9u^2},\qquad
 a+b=-\frac49\int_u^\infty\frac{Y'(s)^2}{s^2}\,ds .
\end{equation}
Finally, the RR potential $C_1$ becomes
\begin{equation}
 \begin{gathered}
 C_1=-i\frac{d_0N}{(2\pi)^2}\,r_h^7\big[\xi^2 W_3+(1-\xi^2)W_6\big]\,d\hat\tau,\\
 W_6'=u^6\big[7+7\varepsilon^2(a+b)+5v\big],\qquad
 W_3'-W_6'=4\varepsilon^2 u^3Y^2-15u^6v ,
 \end{gathered}
\end{equation}
where $W_3(u)$ and $W_6(u)$ vanish at the horizon, so that $C_1$ is regular there.

As a check of this solution, we verify that the D0 charge does not change with $\mu$.
Since varying $C_1$ also changes $F_4$ by $B_2\wedge d\delta C_1$, both RR kinetic terms contribute to the charge.
For this solution, Gauss's law implies that the integral of $*F_2+B_2\wedge *F_4$ over the $S^8$ does not depend on the radius.
In units of the undeformed charge, the second term contributes $\tfrac87\varepsilon^2u^{-3}Y^2$, which the change in the first term cancels exactly.

The classical free energy follows from its derivative with respect to $\mu$, given in Eq.~(5.37b) of~\cite{Santos:2026rrx}.
Integrating this derivative at fixed $T$ gives
\begin{equation}
 \frac{F_{\rm cl}(T,\mu)}{F_{\rm cl}(T,0)}
 =1+\frac{49c}{160\pi^2}\left(\frac{\mu}{T}\right)^2+O\!\left((\mu/T)^4\right).
\end{equation}

\paragraph{The eight-derivative correction.}
We now compute the correction to the free energy, which we denote by $\Delta F$.
We first integrate~\eqref{eq:J8} over the $S^8$.
We then eliminate the derivatives of $Y$ using~\eqref{eq:thermal-bmn-profile} and integration by parts.
This step produces boundary terms.
At large $u$, they are powers of the cutoff with no finite part, so we drop them.
At the horizon, they combine into the term proportional to $c$ below.
At fixed $r_h$, we find
\begin{align}
 \frac{\Delta F(r_h,\mu)}{\Delta F(r_h,0)}
 &=1+\varepsilon^2\left[-\frac{16c}{63}
 +\mathcal{I}\right]+O(\varepsilon^4),\\
 \mathcal{I} &= \int_1^\infty\!\frac{du}{u^{13/2}}\,
 \frac{4099397801-7398073315u^{-7}}{145210884}\,Y(u)^2\simeq 0.2723 .
\end{align}

To convert this result to fixed temperature, we use the regularity of the Euclidean metric at the horizon, which gives
\begin{equation}
 T=\frac{7(d_0\lambda)^{1/3}r_h^{5/2}}{4\pi}\left(1-\frac{16c}{63}\varepsilon^2+O(\varepsilon^4)\right),\qquad
 \varepsilon=\frac{7\mu}{16\pi T}+O\!\left((\mu/T)^3\right).
\end{equation}
At fixed $T$, the mass therefore shifts $r_h$ by the relative amount $\tfrac{32c}{315}\varepsilon^2$.
Since $\Delta F(r_h,0)$ is proportional to $r_h^{23/2}$, the coefficient of $\varepsilon^2$ becomes
\begin{equation}
 -\frac{16c}{63}+\frac{23}{2}\cdot\frac{32c}{315}+\mathcal I=\frac{32c}{35}+\mathcal I .
\end{equation}
Expressing $\varepsilon$ in terms of $\mu/T$, we obtain the coefficients in~\eqref{eq:thermal-bmn-expansion},
\begin{equation}
 \begin{aligned}
 b_0&=\frac{1728701\,(15\pi^2)^{4/5}\,\zeta(3)}{11\cdot 2^{43/5}\,7^{23/5}}\simeq 3.438,\\
 b_2&=\frac{1728701\,15^{4/5}\,\zeta(3)}{11\cdot 2^{83/5}\,7^{13/5}\,\pi^{2/5}}\left(\frac{32c}{35}+\mathcal I\right)\simeq -0.001210.
 \end{aligned}
 \label{eq:thermal-bmn-free}
\end{equation}
The value of $b_0$ agrees with Eq.~(4.9) of~\cite{Herderschee:2026ygp}. That equation quotes a coefficient $a_1$ with the value $-12.375$, which is related to $b_0$ by
\begin{equation}
 b_0=-\frac{5}{18}\,a_1\,.
\end{equation}
Unlike $b_0$, the coefficient $b_2$ depends on the couplings to $H_3$ and $F_4$.\footnote{The Monte Carlo simulations of~\cite{Pateloudis:2022ijr} use the mass parameter $m=\mu/3$ and measure $E=F-T(\partial F/\partial T)_m$. The order-$\alpha'^3$ correction to this energy is $\frac{\Delta E}{N^2\lambda^{1/3}}=(T/\lambda^{1/3})^{23/5}\big[-\frac{18}{5}b_0-\frac{72}{5}b_2(m/T)^2+O((m/T)^4)\big]$, with $-72b_2/5\simeq 0.01742$.}

\paragraph{Boundary terms.}
So far, we have only included the bulk terms of the eight-derivative action.
We now argue that boundary terms do not contribute to $b_2$, following Appendix~A.2 of~\cite{Herderschee:2026ygp}.
We place the boundary at a large radius $R$ and vary $\log r_h$ at fixed $\mu$, $N$ and $R$, counting powers of $R$ in the metric $h_{ij}$.
At order $\mu^2$, the surface measure, including the factor $\rho^{-2}$ in~\eqref{eq:J8}, scales as $R^{37/2}$.
The seven derivatives give $R^{-7}$ and the two flux insertions give $R^{-5}$, for an overall power of $R^{13/2}$.
The dependence on $r_h$ follows from the large-$u$ expansion of $Y$ in~\eqref{eq:thermal-bmn-profile} and from $f$.
The variation of the surface term $I_{\rm surf}$ per unit Euclidean time therefore has the form
\begin{equation}
 \left.\frac{\delta I_{\rm surf}}{\beta}\right|_{\mu^2}
 = \mu^2 R^{13/2}\,\delta\log r_h
 \sum_{m=0}^{2}\sum_{n\geq 0} c_{mn}\left(\frac{r_h}{R}\right)^{2m+7n},
 \qquad \beta=1/T ,
\end{equation}
where $c_{mn}$ are constants.
The sum over $m$ stops at two because this order is quadratic in $Y$.
The constant $c_{00}$ vanishes because the corresponding surface term does not depend on $r_h$.

Thus, only two terms diverge with $R$, and they are proportional to $\mu^2 r_h^2 R^{9/2}$ and $\mu^2 r_h^4 R^{5/2}$.
A shift in $b_2$ would require a term proportional to $\mu^2 r_h^{13/2}$ that is independent of $R$.
However, no such term exists, because $2m+7n$ is an integer.
For the same reason, the local counterterms that subtract the divergences do not shift $b_2$.
The remaining terms are smaller than $\mu^2 r_h^{13/2}$ by at least a factor of $(r_h/R)^{1/2}$.
At fixed $R$, this factor is proportional to $(T/\lambda^{1/3})^{1/5}$, so these terms are sub-leading at low temperature.

As a check of this argument, we reduce the corrected action to two dimensions and remove its higher derivatives using the leading field equations.
We then solve the corrected equations and evaluate Wald's entropy~\cite{Wald:1993nt} at the horizon.
At order $\alpha'^3$, it agrees with $-(\partial\Delta F/\partial T)_{N,\mu}$ from~\eqref{eq:thermal-bmn-free} through order $\mu^2$.

\bibliographystyle{JHEP}
\bibliography{references}

\end{document}